\documentclass[sigconf]{acmart}

\usepackage{acmart-taps}
\AtBeginDocument{%
  }

\usepackage{booktabs}
\usepackage{graphicx}
\usepackage{amsmath}
\usepackage{tabularx}
\usepackage{array}
\usepackage{enumitem}
\usepackage{longtable}
\usepackage{multirow}

\newcommand{\rev}[1]{\textcolor{black}{#1}}

\newcommand{\todo}[1]{\textcolor{black}{#1}}

\newenvironment{promptbox}
  {\begin{quote}\small\ttfamily}
  {\end{quote}}

\newcommand{\promptrole}[1]{%
  \par\vspace{2pt}\noindent{\normalfont\bfseries #1}\par\vspace{2pt}%
}

\newcommand{\promptsub}[1]{%
  \par\vspace{4pt}\noindent{\bfseries #1}\par\vspace{2pt}%
}

\setlist[itemize]{leftmargin=1.3em, itemsep=1pt, topsep=2pt, parsep=0pt}
\setlist[description]{leftmargin=1.3em, labelsep=0.4em, itemsep=2pt,
                       topsep=2pt, parsep=0pt, font=\bfseries}

\copyrightyear{2027}
\acmYear{2027}
\setcopyright{cc}
\setcctype{by-nc-nd}
\acmConference[CHI '27]{Proceedings of the 2027 CHI Conference on Human Factors in Computing Systems}{May 10--14, 2027}{Pittsburgh, PA, USA}
\acmBooktitle{Proceedings of the 2027 CHI Conference on Human Factors in Computing Systems (CHI '27), May 10--14, 2027, Pittsburgh, PA, USA}
\acmDOI{10.1145/3856830.3875678}
\acmISBN{979-8-4007-3071-9/2027/05}

\newcommand{\sys}[0]{\textsc{StrengthsPal}}

\begin{document}

\title[StrengthsPal: Leveraging Personal Strengths to Navigate Everyday Activities]{StrengthsPal: Leveraging Personal Strengths to Navigate Everyday Activities Through Strengths-Informed Suggestions}

\author{Shuchang Xu}
\authornote{Contributed equally to this research.}
\orcid{0000-0002-7642-9044}
\affiliation{
  \department{Media Lab}
  \institution{MIT}
  \city{Cambridge}
  \state{Massachusetts}
  \country{USA}
}
\affiliation{
  \department{Department of Computer Science and Engineering}
  \institution{The Hong Kong University of Science and Technology}
  \city{Hong Kong}
  \country{China}
}
\email{shuchang@media.mit.edu}

\author{Wazeer Zulfikar}
\authornotemark[1]
\orcid{0009-0008-7753-8817}
\affiliation{%
  \department{Media Lab}
  \institution{MIT}
  \city{Cambridge}
  \state{Massachusetts}
  \country{USA}
}
\email{wazeer@media.mit.edu}

\author{Manasi Vaidya}
\orcid{}
\affiliation{
  \department{Media Lab}
  \institution{MIT}
  \city{Cambridge}
  \state{Massachusetts}
  \country{USA}
}
\email{manasiv@media.mit.edu}

\author{Brian A. Smith}
\orcid{0000-0003-2540-0839}
\affiliation{
    \institution{Columbia University}
    \city{New York}
    \state{New York}
    \country{USA}
}
\email{brian@cs.columbia.edu}

\author{Pattie Maes}
\orcid{0000-0002-7722-6038}
\affiliation{%
  \department{Media Lab}
  \institution{MIT}
  \city{Cambridge}
  \state{Massachusetts}
  \country{USA}
}
\email{pattie@media.mit.edu}

\begin{abstract}
Applying personal character strengths in everyday life provides significant psychological benefits for young adults. 
However, translating abstract knowledge of personal strengths into concrete actions in daily situations is cognitively demanding. 
We present \sys{}, a mobile system that provides \rev{lightweight, on-demand} support for applying personal strengths to everyday activities through personalized, strengths-informed suggestions. 
Grounded in the \textit{Aware}--\textit{Explore}--\textit{Apply} model of strengths intervention, 
\sys{} allows users to describe an activity at any time and receive a curated set of suggestions tailored to their character strengths, 
enabling them to explore different ways of enacting personal strengths in their daily contexts. 
A two-week randomized field study ($N=34$) showed that \sys{} significantly improved participants' strengths knowledge, strengths use, self-efficacy, and mental well-being. 
Behavioral analyses further showed that participants valued suggestions that aligned with their situational needs and practical constraints. 
\rev{We derive design implications for technologies that support strengths use and mental well-being in everyday life.}
\end{abstract}



\begin{teaserfigure}
  \centering
  \includegraphics[width=0.76\textwidth]{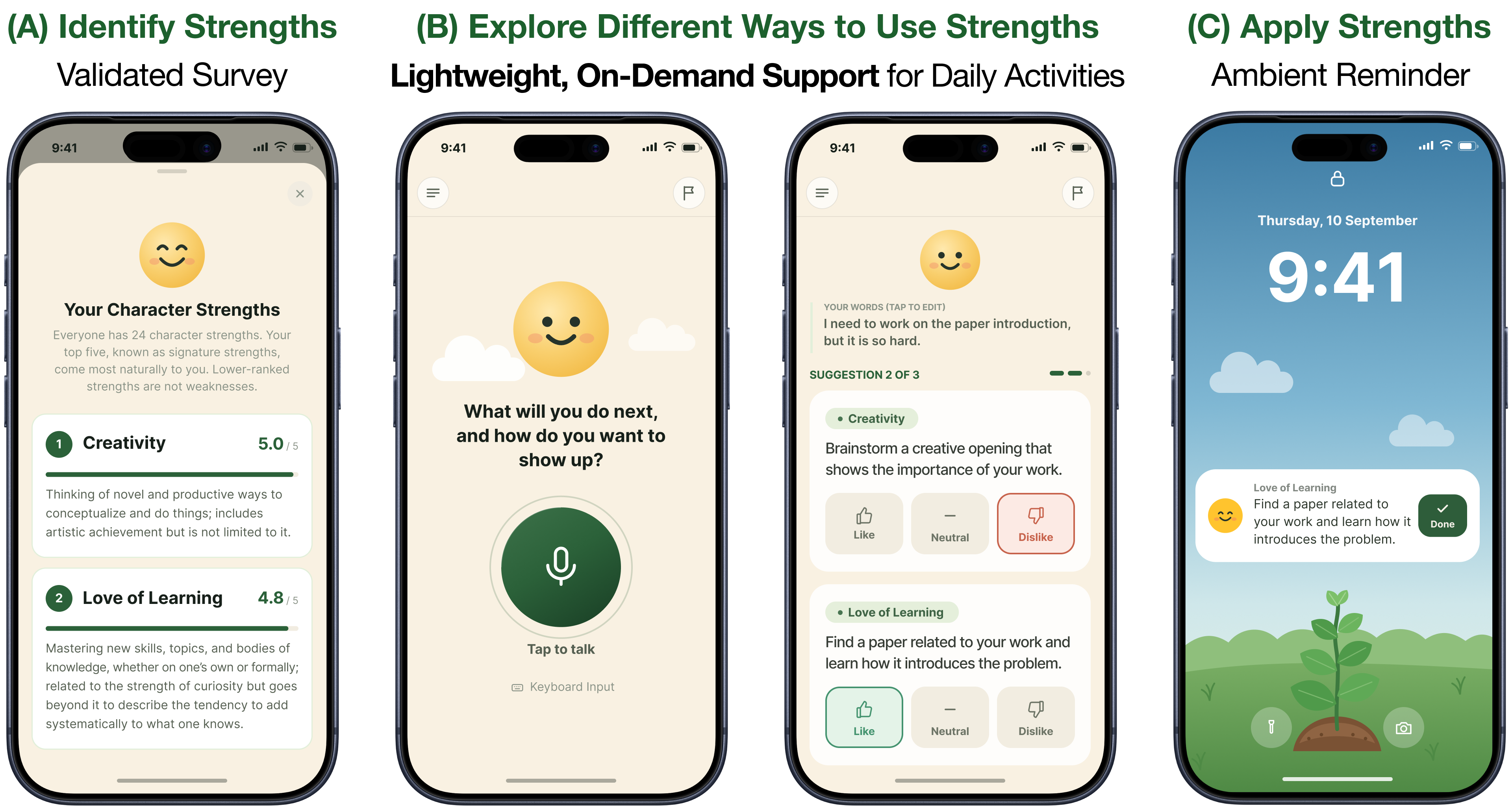}
  \caption{
  \sys{} is a mobile application that provides \rev{lightweight, on-demand} support for applying personal character strengths in everyday activities. In this example, it supports a user who is struggling to write a paper introduction. 
  \sys{} is grounded in the \textit{\textbf{Aware}}--\textit{\textbf{Explore}}--\textit{\textbf{Apply}} model of strengths intervention \cite{strengths_intervention,quinlan2012character,niemiec2018character}, which organizes the experience into three stages. (A) \textit{\textbf{Aware}}: During onboarding, users identify their character strengths through a research-validated survey. (B) \textit{\textbf{Explore}}: At any time during the day, users can describe an upcoming activity and receive a curated set of suggestions tailored to their strengths profile. They can then review the suggestions and select the one that best fits their needs. (C) \textit{\textbf{Apply}}: After a suggestion is selected, \sys{} provides ambient lock-screen reminders to support users in applying their strengths during the activity.
  }
  \label{fig:teaser}
\end{teaserfigure}

\maketitle


\section{Introduction}

Young adulthood is a developmental period marked by challenges across education, employment, relationships, and independent living \cite{settersten2019frontier,arnett2000emerging}. 
Developing effective ways to navigate these challenges is important for fostering self-efficacy and well-being \cite{schulenberg2004taking}. 
One resource that can support this process is an individual's \textit{character strengths} \cite{strengths_intervention,quinlan2012character} --- positive qualities reflected in people's thoughts, feelings, and behaviors, such as creativity, curiosity, and perseverance. 
Prior research has shown that applying character strengths in daily life 
supports effective coping with challenges \cite{van2019strengthening,toback2016outcomes}, 
strengthens motivation and engagement \cite{bakker2021personal,anderson2024relationships}, 
and promotes self-efficacy and mental well-being \cite{van2016strengths,govindji2007strengths,mental_well_being,linley2010using}.

Despite these benefits, people often struggle to apply their character strengths without guidance~\cite{linley2007character,niemiec2018character,wagner2021character}. 
Because character strengths are abstract qualities, using them intentionally requires translating them into concrete, context-specific actions \cite{abstract_to_concrete_action}, which is cognitively demanding \cite{niemiec2018character,wagner2021character}. 
\rev{
Strengths-based coaching supports this process through iterative exploration and reflection, helping individuals explore different ways to apply their strengths~\cite{niemiec2018character,biswas2011dynamic}.
Yet, this process requires substantial time and sustained engagement~\cite{niemiec2024coaching,duan2019examining}, making it difficult to integrate into everyday life. 
Interactive systems offer an opportunity to make strengths exploration more accessible through brief, on-demand interactions. 
However, translating an iterative exploration practice into brief interactions poses two key challenges.
First, given the diverse ways in which strengths can be expressed~\cite{niemiec2018character}, it is challenging to curate a limited set of suggestions that enables meaningful strengths exploration within brief interactions.
Second, it remains unclear whether such brief interactions can yield psychological benefits and how individuals would engage with them in daily life.}

\begin{figure*}[!h]
    \centering
    \includegraphics[width=1.0\linewidth]{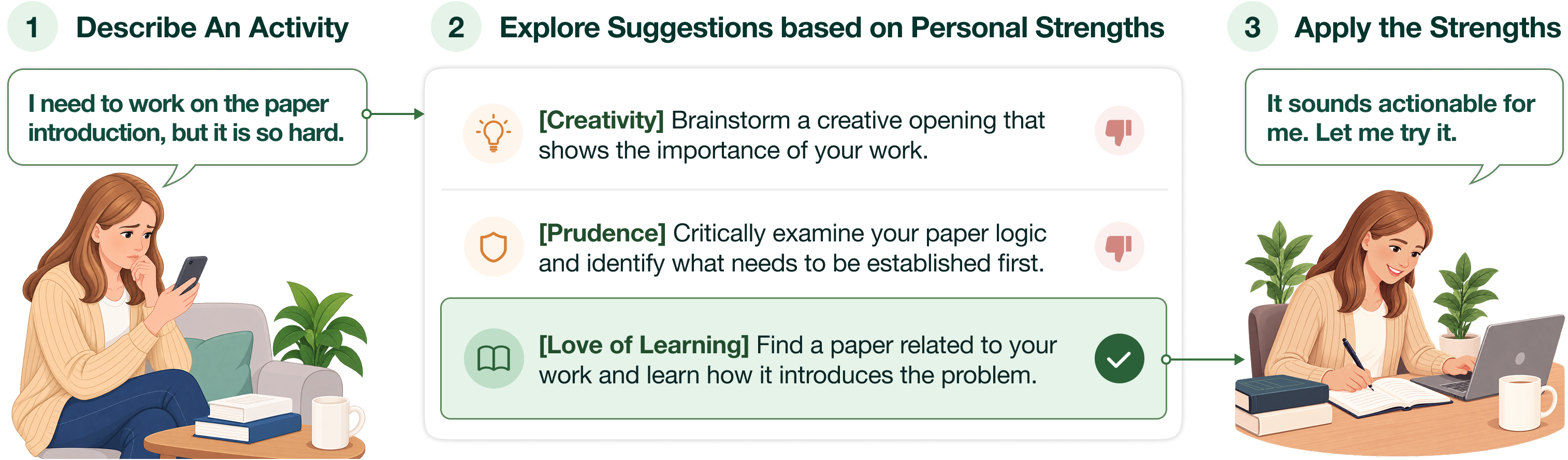}
    \caption{Overview of the \sys{} interaction flow. Users briefly describe an upcoming activity by voice to receive a curated set of strengths-informed suggestions, which they can evaluate, select, and incorporate into their plans.}
    \label{fig:user_scenario}
\end{figure*}

\rev{To address these challenges, we present \sys{}, a mobile application that provides lightweight, on-demand support} for exploring how to apply personal character strengths to everyday activities through strengths-informed suggestions. 
At any point during the day, users can briefly describe an upcoming activity by voice, and \sys{} generates a curated set of suggestions tailored to both the activity and their strengths profile.
\rev{Drawing on strengths-based intervention practices~\cite{niemiec2018character,niemiec2021practice,peterson2004character}, \sys{} curates suggestions by balancing three considerations: personal strength salience, situational alignment, and novelty of perspective.
It further employs a low-latency generation pipeline that delivers these suggestions within seconds (3.14 seconds on average).} 
Users can then evaluate, select, and incorporate suggestions that fit their needs and circumstances (Figure~\ref{fig:user_scenario}).

\rev{To examine the psychological benefits of this approach and how individuals engage with it in everyday life,} we conducted a two-week, randomized, between-subjects field study with 34 young adults. We compared \sys{} with an ablated version that provided activity-specific suggestions without incorporating users' personal strengths. Our study addressed four research questions:

\textbf{(RQ1) Strengths Knowledge and Use:} How does \sys{} affect users' knowledge and use of their strengths?

\textbf{(RQ2) Self-Efficacy and Well-Being:} How does \sys{} affect users' self-efficacy and mental well-being?

\textbf{(RQ3) Engagement with Suggestions:} How do users evaluate and act on \sys{}'s suggestions?

\textbf{(RQ4) Directions for Improvement:} How do users want \sys{}'s approach to be improved to better support them in applying their strengths in everyday life?

Results showed that, compared with activity-specific suggestions, strengths-informed suggestions produced significantly greater improvements in strengths knowledge ($p<.05$), strengths use ($p<.001$), self-efficacy ($p<.01$), and mental well-being ($p<.05$). 
Participant feedback indicated that strengths-informed suggestions were especially helpful for intentionally applying personal strengths to cope with challenges and reframe difficult situations. 
Yet, participants rated strengths-informed suggestions less favorably overall than activity-specific suggestions (59.7\% vs.\ 69.1\%), particularly when the selected strengths did not align with their situational needs and practical constraints. 
Together, these findings highlight the potential of interactive systems to promote strengths awareness and mental well-being in daily life and underscore the importance of context-sensitive, practical guidance.

In summary, our contributions are threefold:
\begin{itemize}
\item We present \sys{}, a mobile system that supports people in exploring how to apply their character strengths to their everyday activities through strengths-informed suggestions.
\item We report a two-week randomized field study ($N=34$) that demonstrates the benefits of everyday strengths-informed suggestions for strengths knowledge, strengths use, self-efficacy, and mental well-being.
\item We identify the importance of tailoring strengths-based support to users' situational needs and derive implications for systems that support strengths use and mental well-being in daily life.
\end{itemize}



\section{Background and Related Work}
Our work builds on prior research in three core areas: (1) character strengths and strengths interventions, (2) strengths-based approaches in HCI, and (3) \rev{positive computing and mental well-being technologies}.

\subsection{Character Strengths and Strengths Interventions}
Character strengths are positive qualities expressed through an individual's thoughts, feelings, and behaviors, such as curiosity, perseverance, and kindness \cite{peterson2004character,niemiec2018character}. 
Prior experimental research has shown that intentionally using character strengths in daily life provides significant psychological benefits \cite{seligman2005positive,proyer2015strengths,forest2012harmonious}, including increased happiness \cite{proyer2015strengths}, reduced depressive symptoms \cite{seligman2005positive}, greater self-efficacy \cite{van2019strengthening}, and improved mental well-being \cite{gander2024character,mental_well_being}. 
To help individuals identify their character strengths, Peterson and Seligman developed the Values in Action (VIA) framework \cite{peterson2004character}, which comprises 24 character strengths organized under six broader virtues. 
The accompanying VIA strengths survey\footnote{The VIA survey is available at: \url{https://www.viacharacter.org/surveys/takesurvey}} has been validated in prior research \cite{linley2007character,niemiec2020six} and enables individuals to identify the relative ranking of their strengths.

However, identifying one's strengths does not necessarily translate into using them effectively in daily life.
\rev{The \textit{Aware}--\textit{Explore}--\textit{Apply} model of strengths intervention emphasizes exploration as a critical step in translating strengths awareness into action~\cite{niemiec2018character,niemiec2021practice}.
Rather than prescribing specific actions, strengths exploration involves helping individuals consider different ways to apply their strengths and determine what fits their circumstances~\cite{niemiec2018character,niemiec2021practice}.
Existing strengths-based interventions facilitate this process through iterative, coach-guided discussions~\cite{niemiec2018character,duan2019examining}.
However, such interventions involve sessions lasting one to several hours~\cite{duan2019examining,dubreuil2016facilitating}, limiting opportunities for individuals to engage in strengths exploration as everyday situations arise.
How to facilitate meaningful strengths exploration through brief interactions in daily life remains underexplored.}
To address this gap, we designed \sys{} to support lightweight strengths exploration through curated, personalized suggestions. We conducted a field study to examine the psychological effects of this approach and how people engage with it.

\subsection{Strengths-Based Approaches in HCI}
Recent HCI research has increasingly adopted strengths-based approaches that foreground people's existing strengths rather than deficits \cite{assets-based-design-chi2019,assets-based-design-chi20,neurodiversity-chi2024,personas-strengths-chi2026}. Specifically, this work has developed along two lines: (1) supporting people in recognizing their strengths, and (2) adopting strengths-based perspectives in technology design.

\subsubsection{\textbf{Recognizing Personal Strengths}} 
One line of work examines how technology can help people recognize their strengths, particularly in workplace contexts \cite{everyday-success-chi20,personas-strengths-chi2026}. 
For example, Avrahami et al. \cite{everyday-success-chi20} developed a web-based system that helps knowledge workers record daily work highlights, showing that reflection on positive work experiences can improve engagement and motivation. 
Similarly, Hui et al. \cite{personas-strengths-chi2026} showed that guided reflection can help job seekers better communicate their strengths on job-seeking platforms. These studies illustrate how technology can foster awareness and communication of personal strengths. 
However, comparatively little work has examined how technology can support people in \emph{applying} their strengths in daily life. 
Our work addresses this gap by developing an interactive system that helps people explore different ways to incorporate their strengths into everyday activities.

\subsubsection{\textbf{Strengths-Based Design}} 
A second line of work adopts strengths-based perspectives in technology design, particularly in research with marginalized communities \cite{assets-based-design-chi2019,assets-based-design-cscw20,neurodiversity-chi2024,assets-based-design-chi20,sex-trafficking-chi20,sonic_stage}. 
For example, Gautam et al. \cite{sex-trafficking-chi20} developed a web application to support sex-trafficking survivors in recovering from trauma by leveraging their existing strengths in social bonds. 
Similarly, Wong-Villacres et al. \cite{assets-based-design-chi20} and Cho et al. \cite{assets-based-design-chi2019} co-designed technologies with low-income families, showing how families’ strengths and resourcefulness in pursuing learning opportunities can shape technology design. 
Hall et al. \cite{neurodiversity-chi2024} extended this strengths-based perspective to neurodivergent people, showing how they draw on strengths such as emotional regulation and problem-solving in workplace settings. 
Together, these studies show how attending to people’s existing strengths can reveal new opportunities for technology design. 
However, strengths-based design research has largely focused on marginalized communities, with limited attention to young adults, who often struggle to recognize and apply their strengths in daily life \cite{toback2016outcomes,linley2007character}. Our work thus examines how strengths-based technologies can help young adults draw on their existing strengths as resources for navigating everyday activities.

\subsection{\rev{Positive Computing and Mental Well-Being Technologies}}
\rev{We situate \sys{} within the broader field of positive computing and review two related areas of mental well-being technologies: journaling and mindfulness.}

\subsubsection{\rev{\textbf{Positive Computing}}}
\rev{Positive computing advocates technologies that foster psychological well-being and human potential~\cite{calvo2014positive,calvo2016computing,calvo20172nd}. Beyond preventing and treating mental illness, this line of research emphasizes opportunities for technology to actively cultivate positive psychological functioning~\cite{calvo2018toward}. Our work follows this direction by helping individuals draw on their personal strengths as psychological resources for navigating daily life.}

Positive computing emphasizes grounding technology design in psychological theories~\cite{calvo2014positive}. One influential example is self-determination theory (SDT), which identifies autonomy, competence, and relatedness as basic psychological needs~\cite{peters2018designing,ballou2026self}. Drawing on SDT, Peters~\cite{peters2023wellbeing} developed a set of design heuristics that emphasize meaningful choices and non-directive communication. These principles inform our approach of presenting alternative ways to apply personal strengths while allowing users to determine what best fits their circumstances. 
\rev{Another important challenge in positive computing is integrating psychological support into everyday life. Prior work has identified time constraints and limited personal relevance as barriers to engagement with well-being technologies~\cite{zhang2025health}, highlighting the importance of designing psychological support that accommodates users' existing routines and situational needs~\cite{zhang2025beyond}. Building on these insights, \sys{} provides lightweight, on-demand support for exploring how personal strengths can be applied to upcoming activities, rather than requiring users to set aside dedicated time for strengths-based practice.}

\subsubsection{\textbf{Journaling}}
Journaling has been widely explored in HCI as a technology-mediated practice for supporting well-being.
Prior work has examined how journaling can help people recall positive memories \cite{chi25_journeys_to_past},
practice gratitude \cite{alpchi26_positive_journaling,chiea26_gratitude_journaling},
reflect on personal experiences \cite{sel_vr_reflect,chi24_social_journal},
and engage in AI-supported reflection \cite{chiea25_ai_journaling,resonance_ah25,diary_mate_chi24}.
For example, Jang et al. examined how reflecting on past moments of pride through journaling can promote positive affect \cite{chi25_journeys_to_past},
while Zhao et al. investigated gratitude journaling as a strategy for coping with stress \cite{chiea26_gratitude_journaling}.
Zulfikar et al. further showed how AI-augmented journaling may reduce depressive symptoms among young adults \cite{resonance_ah25}. 
A common emphasis across these approaches is helping individuals \textit{reflect on past experiences} and derive psychological benefits from such reflection.

\subsubsection{\textbf{Mindfulness}}
While journaling often involves reflecting on past experiences, \rev{mindfulness emphasizes cultivating nonjudgmental awareness of one's thoughts, feelings, and sensations in the \textit{present moment}~\cite{calvo2014positive,terzimehic2019review}.}
HCI researchers have explored various ways of supporting mindfulness through interactive technologies~\cite{mindful_agents_chi26,soul_garden_chiplay25,chiea22_mindfulness}. 
For example, Wu et al. developed MindfulAgents, a multi-agent system that provides personalized support for daily mindfulness practice \cite{mindful_agents_chi26}.
Similarly, SoulGarden uses gamified meditation to promote mindfulness and well-being \cite{soul_garden_chiplay25}.
\rev{Seah et al. investigated how conversational agents could support mindfulness practices tailored to the needs and capabilities of individuals with dementia and their caregivers \cite{seah2022designing}.
Beyond formal meditation practices, researchers have explored how mindfulness can be cultivated during everyday activities.
For example, Tiersen and Calvo investigated how tangible interfaces can provide subtle feedback to support mindful awareness and self-regulation during smartphone use \cite{tiersen2021holdable}.} 
\rev{Complementing the retrospective focus of journaling and the present-oriented focus of mindfulness, \sys{} takes a \textit{prospective approach} to supporting mental well-being. Specifically, we investigate how interactive technologies can help individuals mobilize their existing psychological resources to navigate upcoming situations.}



\section{\sys{}}
\sys{} is a system that supports young adults in exploring ways to apply their character strengths to daily activities through strengths-informed suggestions. 
It is grounded in the \textit{Aware}--\textit{Explore}--\textit{Apply} model of strengths intervention \cite{niemiec2018character,niemiec2021practice}, which emphasizes exploring different ways to enact personal strengths in specific situations. 
At any time during the day, users can briefly describe an upcoming activity by voice and receive a curated set of action suggestions tailored to both the activity and their character strengths. 
By presenting several ways to approach the activity, these suggestions help users explore how their strengths can be enacted within their own daily contexts. 
In the following, we first present a user walkthrough and then describe the suggestion generation pipeline.

\begin{figure*}[!h]
    \centering
    \includegraphics[width=0.953\linewidth]{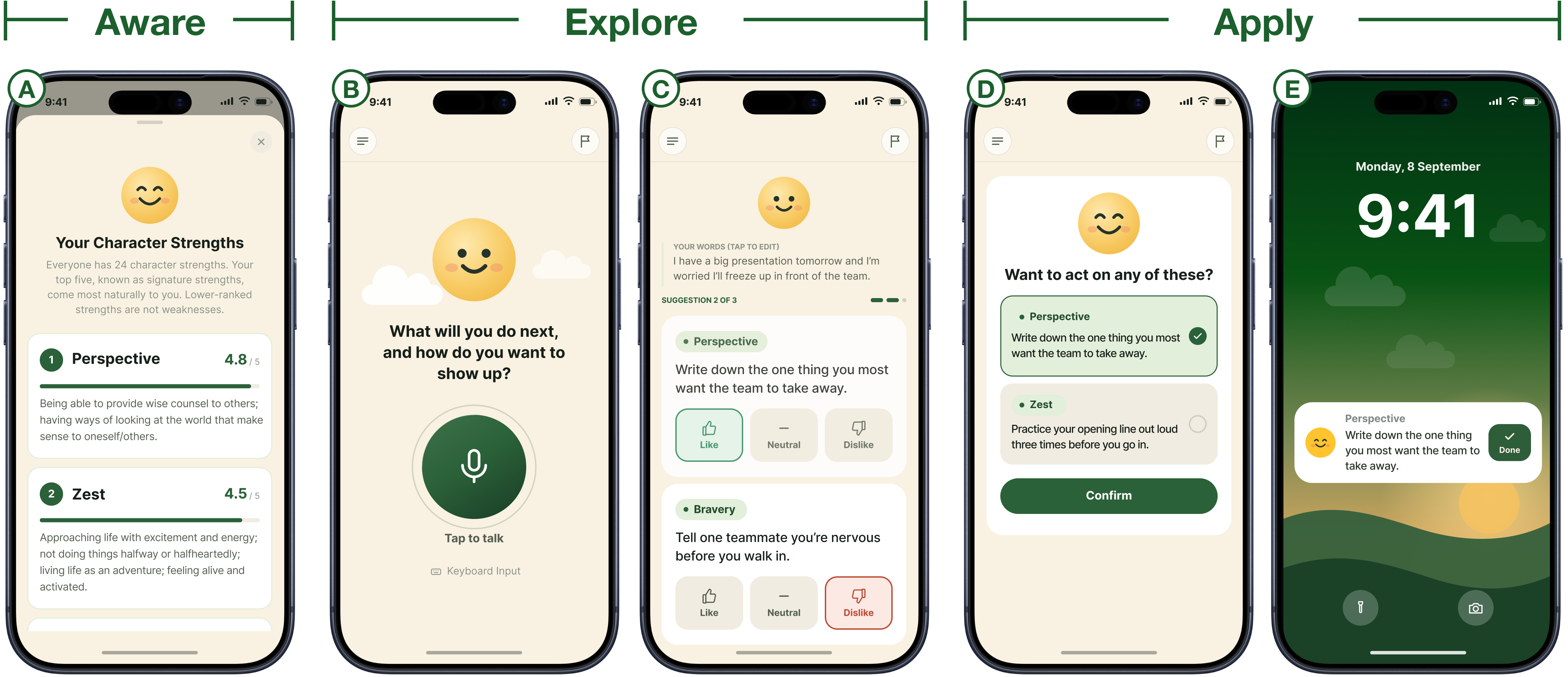}
    \caption{A walkthrough of \sys{}.
(A) When users first enter \sys{}, they are guided to complete a research-validated strengths assessment \cite{peterson2006values} and receive a personalized strengths report.
(B) When users encounter an everyday activity they would like help with, they can describe the upcoming activity using voice input.
(C) \sys{} provides three curated suggestions based on the activity and the user's strengths profile, allowing users to rate each suggestion as \textit{Like}, \textit{Neutral}, or \textit{Dislike}.
(D) Suggestions marked as \textit{like} are presented again, allowing users to choose one to act on.
(E) Once a user chooses to act on a suggestion, it appears on the lock screen as a reminder and can be marked as complete after the action is carried out.}
    \label{fig:walkthrough}
\end{figure*}

\subsection{User Walkthrough}
To demonstrate \sys{}, we follow Melly, a young adult seeking to understand and apply her strengths in everyday life. \sys{} supports her in this process through three stages: \textit{Aware}, \textit{Explore}, and \textit{Apply}.

\subsubsection{\textbf{Aware}}
On first entering \sys{}, Melly is guided to complete a research-validated character strengths assessment \cite{peterson2006values}. 
Upon completing the assessment, she receives a personalized report presenting her strengths, their rankings, and descriptions of what each strength means (see Figure~\ref{fig:walkthrough}A). 
This report serves as her strengths profile within \sys{}, providing the basis for subsequent personalized interactions.

\subsubsection{\textbf{Explore}} 
When Melly is preparing for an upcoming activity, she can use \sys{} to explore ways of approaching it through her strengths (see Figure~\ref{fig:walkthrough}B). 
For example, before an upcoming presentation that she feels worried about, she asks \sys{}, ``\textit{I have a big presentation tomorrow and I’m worried I’ll freeze up.}'' 
Based on both the activity and her strengths, \sys{} presents several possible approaches (see Figure~\ref{fig:walkthrough}C). 
``\textit{[Strength - Perspective] Write down the one thing you most want the team to take away.}'' 
``\textit{[Strength - Bravery] Tell one teammate you're nervous before you walk in.}'' 
``\textit{[Strength - Zest] Practice your opening line out loud three times before you go in.}''
Melly considers the suggestions one at a time and evaluates how well each fits her needs. 
She finds the \textit{Perspective} and \textit{Zest} suggestions practical, so she marks both as liked. 
In contrast, the \textit{Bravery} suggestion feels less helpful for her situation, so she marks it as disliked.

\subsubsection{\textbf{Apply}}
After evaluating the suggestions, Melly decides to act on the \textit{Perspective} suggestion (see Figure~\ref{fig:walkthrough}D). 
Rather than focusing on her worries about the presentation, she begins to think about what she wants to convey to her team. 
This approach allows Melly to reframe a stressful presentation as an activity that feels more enjoyable to her: sharing her perspective and providing wisdom to others. 
The selected suggestion also appears on her lock screen as an ambient reminder (see Figure~\ref{fig:walkthrough}E). Once she has followed through on it, she marks the activity as complete. 
Through this experience, Melly not only takes a concrete step toward completing her task but also develops a more specific understanding of what her strength of \textit{Perspective} can look like in practice. Over time, experiences like this could help her recognize how abstract strengths can be translated into actionable strategies for everyday activities.

\subsection{Suggestion Generation Principles}
\rev{To support strengths exploration through lightweight interactions in everyday life, 
\sys{} generates a curated set of suggestions for users to evaluate in light of their own circumstances, rather than prescribing a specific action~\cite{niemiec2018character}.} 
Drawing on prior strengths-based intervention practices~\cite{niemiec2018character,niemiec2021practice,peterson2004character}, we identified key characteristics of effective strengths use and derived three principles to guide suggestion generation.

\textbf{(D1) Prioritize highly ranked strengths, while considering contextually relevant lower-ranked strengths.} 
Individuals tend to use their highly ranked strengths more frequently and effectively \cite{niemiec2018character,peterson2004character}. Accordingly, \sys{} gives greater priority to highly ranked strengths when generating suggestions. 
It may also draw on lower-ranked strengths when they are particularly well suited to the user's current situation.

\textbf{(D2) Match strengths to the user's activity and goal.} 
The usefulness of a strength depends on the context in which it is applied \cite{niemiec2018character}. For example, prudence may be more useful than humor when preparing for a formal meeting. \sys{} therefore evaluates strengths in relation to the user's current activity and goal, and translates relevant strengths into context-appropriate actions.

\textbf{(D3) Introduce perspectives beyond the user's current framing.} 
Strengths can offer alternative ways of interpreting and approaching the same situation \cite{niemiec2020six}. 
For example, a stressful grant-writing task may also be viewed as an opportunity to exercise creativity, curiosity, or teamwork. 
\sys{} therefore prioritizes suggestions that introduce new perspectives beyond those already reflected in the user's framing.

\begin{figure*}[h]
    \centering
    \includegraphics[width=0.9\linewidth]{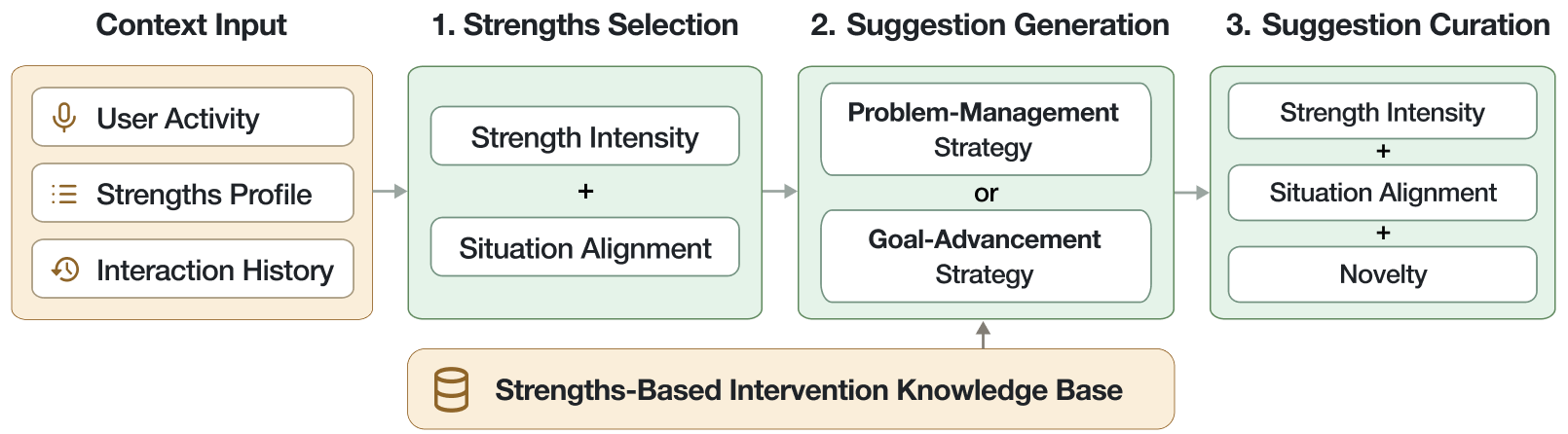}
    \caption{The pipeline generates strengths-informed suggestions using user activity, strengths profiles, and interaction history as inputs. It consists of three stages: (1) strengths selection, (2) suggestion generation, and (3) suggestion curation. Interaction history is used to suppress repetitive and previously disliked suggestions. The Strengths-Based Intervention Knowledge Base serves as the knowledge source for linking strengths to relevant actions and informing suggestion generation.}
    \label{fig:pipeline}
\end{figure*}

\subsection{Suggestion Generation Pipeline}

\subsubsection{\textbf{\rev{Design Rationale}}}
\rev{The three design principles (\textbf{D1}--\textbf{D3}) may compete in practice. For example, a highly ranked strength may be less relevant to the user's immediate needs, while a novel perspective may be less actionable. 
To balance these competing goals, we formulate suggestion generation as a \textbf{multi-objective} problem that curates meaningful options for users to explore.
Another key consideration is \textbf{low latency}, which is essential for supporting brief, on-demand interactions in everyday life. To address both suggestion quality and generation efficiency, we decompose the generation process into three stages (Figure~\ref{fig:pipeline}): (1) selecting relevant strengths, (2) generating candidate suggestions, and (3) curating the final set. We describe each stage below.}

\subsubsection{\textbf{Strengths Selection}}
After a user describes an activity, the pipeline identifies strengths that are both personally salient (\textbf{D1}) and relevant to the current situation (\textbf{D2}). For each strength \(\boldsymbol{s}\), the system computes:
\[
\begin{aligned}
\mathrm{\textbf{StrengthSelection}}(\boldsymbol{s})
&= w_a\ \mathrm{\textbf{StrengthIntensity}}(\boldsymbol{s}) \\
&+ w_b\ \mathrm{\textbf{SituationAlignment}}(\boldsymbol{s})
\end{aligned}
\]

\(\mathrm{\textbf{StrengthIntensity}}(\boldsymbol{s})\) represents the prominence of strength \(\boldsymbol{s}\) in the user's VIA strengths profile \cite{peterson2006values}. Scores are normalized to the range 0--1, with higher values indicating greater prominence. 
\(\mathrm{\textbf{SituationAlignment}}(\boldsymbol{s})\) captures how relevant the strength is to the user's described activity. The score is obtained using Gemini \cite{comanici2025gemini} to assess strength--situation relevance and is normalized to the range 0--1. Together, these components balance a strength's personal salience with its situational relevance. The five strengths with the highest scores are selected for suggestion generation.

\subsubsection{\textbf{Suggestion Generation}}
For each selected strength, the system generates a concrete, actionable suggestion using retrieval-augmented generation \cite{lewis2020retrieval}. 
It first retrieves relevant few-shot examples from a curated corpus of strengths-based intervention practices \cite{niemiec2018character}. 
These examples illustrate how different strengths can be translated into specific actions. 
Conditioned on the retrieved examples, the user's context, and the selected strength, 
a large language model (Gemini \cite{comanici2025gemini}) generates a suggestion using one of two strategies. 
{When the user describes a challenge,} the system adopts a \textbf{problem-management strategy} \cite{niemiec2020six}, applying the selected strength to ``\textit{help the user constructively reframe or respond to that challenge.}'' 
{When no explicit challenge is present,} the system adopts a \textbf{goal-advancement strategy} \cite{linley2010using}, applying the strength to ``\textit{identify a small, concrete next step toward the user's goal.}'' 
To promote novelty (\textbf{D3}) and personalization, the model is also instructed to avoid suggestions similar to those previously shown or disliked by the user. The user's 30 recently shown and 30 recently disliked suggestions are provided as additional generation context.

\subsubsection{\textbf{Suggestion Curation}}
The final stage ranks the generated candidates and determines which suggestions to present to the user. For each candidate suggestion \(\boldsymbol{g}\), generated from strength \(\boldsymbol{s}\), the system computes a curation score:

\[
\begin{aligned}
\mathrm{\textbf{SuggestionCuration}}(\boldsymbol{g})
&= w_1\ \mathrm{\textbf{StrengthIntensity}}(\boldsymbol{s}) \\
&+ w_2\ \mathrm{\textbf{SituationAlignment}}(\boldsymbol{g}) \\
&+ w_3\ \mathrm{\textbf{Novelty}}(\boldsymbol{g})
\end{aligned}
\]

This score jointly balances the three design principles (\textbf{D1}--\textbf{D3}). First, \(\mathrm{\textbf{StrengthIntensity}}(\boldsymbol{s})\) prioritizes suggestions grounded in strengths that are more salient to the user, supporting personal strengths relevance (\textbf{D1}). Second, \(\mathrm{\textbf{SituationAlignment}}(\boldsymbol{g})\) evaluates how well the suggested action aligns with the user's activity and goal, supporting situational alignment (\textbf{D2}). Third, \(\mathrm{Novelty}(\boldsymbol{g})\) measures the extent to which the suggestion introduces a new perspective beyond what the user has already articulated, supporting novelty (\textbf{D3}). Situation alignment and novelty are scored by Gemini \cite{comanici2025gemini} based on the user's activity description, with both scores normalized to the range 0--1. 
Together, these components allow \sys{} to prioritize suggestions that draw on the user's salient strengths, fit the current situation, and introduce perspectives beyond the user's existing framing. The three highest-scoring suggestions are retained and presented one at a time, enabling users to focus on evaluating each suggestion individually.

\subsection{Implementation Details}

\subsubsection{\textbf{System and Pipeline}}
\sys{} was implemented as a mobile application installed on participants' personal phones. The client communicates with a Node.js server that executes the suggestion-generation pipeline, which uses Gemini 2.5 Flash \cite{comanici2025gemini} for language-model-based components and ElevenLabs Scribe \cite{elevenlabs_scribe_2025} for voice transcription. 
Across 382 requests in the field study, the mean server-side pipeline latency was 3.14 seconds (SD = 1.26).

\subsubsection{\textbf{\rev{Weight Selection}}}
\todo{
The three design principles (D1--D3) support complementary aspects of strengths exploration. To reflect their complementary roles without systematically prioritizing any single criterion, we adopted equal weights ($w_a=w_b=1;\ w_1=w_2=w_3=1$) as an initial design choice. 
To assess whether this configuration was acceptable for deployment, we conducted a pilot with five independent testers. 
We measured suggestion acceptability as \textit{the proportion of activities for which users liked at least one suggestion}.
The pilot yielded an acceptability rate of 88.4\% across 43 activities. Based on this preliminary result, we retained the configuration for the field study, which yielded a comparable rate of 85.6\% across 382 activities (Section~\ref{sec:RQ3_mismatch}).
}

\subsubsection{\textbf{Privacy and Safety}} 
To protect user privacy, all cloud-based model services used by \sys{} were configured with no-data-retention policies. 
Because \sys{} is designed to support strengths use in everyday activities rather than provide mental health intervention, 
we take care to avoid offering suggestions when users may require professional mental-health support. 
Specifically, we implement a prompt-based, few-shot safety classifier that distinguishes signs of serious psychological distress (e.g., severe depression or anxiety) from mild everyday concerns (e.g., ``\textit{I'm a little stressed about work.}''). 
When serious distress is detected, \sys{} withholds AI-generated suggestions and instead directs the user to professional support resources. 
\rev{We evaluated the classifier on a mental health crisis benchmark~\cite{arnaiz2026between}, obtaining an F1 score of 84.0\%, recall of 87.8\%, precision of 80.6\%, and accuracy of 86.4\%. The higher recall relative to precision is consistent with our conservative safety strategy, which prioritizes detecting potentially concerning entries over avoiding false alarms. During the field study, the classifier flagged seven entries, none of which were deemed to require safety intervention upon manual review by the research team.
Future work could explore training classifiers on domain-specific datasets~\cite{arnaiz2026between} to improve reliability.}



\section{Two-Week Field Study}
We evaluated \sys{} in a two-week, between-subjects, randomized field study with 34 young adults. We investigated the effects of \sys{} on participants’ knowledge and use of their strengths (RQ1), self-efficacy and mental well-being (RQ2), engagement with system suggestions (RQ3), and opportunities for improvement (RQ4). \rev{The study protocol was approved by the university's Institutional Review Board.}

\subsection{Participants}
We recruited participants through a university research lab that maintained a participant pool across the United States. Participants were eligible if they (1) were young adults aged 18--29, (2) were interested in learning about their personal strengths, and (3) were willing to use the study system for two weeks. 
A total of 40 participants enrolled in the study, of whom 34 completed the full two-week study. 
Six participants dropped out because they did not complete the required mid- or post-study survey. 
\rev{As shown in Table~\ref{tab:dropouts}, although the timing of dropout varied across participants, both conditions had three dropouts, resulting in 17 participants completing the study in each condition.}

\begin{table}[htbp]
    \centering
    \small
    \setlength{\tabcolsep}{4pt}
    \caption{\rev{Participant dropouts by condition.}}
    \label{tab:dropouts}
    \resizebox{\columnwidth}{!}{%
    \begin{tabular}{llll}
        \toprule
        \rev{\textbf{Condition}} & \rev{\textbf{Missed survey}} & \rev{\textbf{$N$}} & \rev{\textbf{Last active day(s)}} \\
        \midrule
        \rev{Strengths-Informed} & \rev{Mid-study survey} & \rev{2} & \rev{2, 6} \\
        & \rev{Post-study survey} & \rev{1} & \rev{11} \\
        \midrule
        \rev{Activity-Specific} & \rev{Mid-study survey} & \rev{3} & \rev{1, 3, 4} \\
        \bottomrule
    \end{tabular}%
    }
\end{table}

Among the 34 participants who completed the study, 23 identified as female, nine as male, and two as non-binary. 
Participants ranged in age from 18 to 28 years ($M = 24.1$, $SD = 2.8$). 
Sixteen participants were students, 17 were employed, and one reported another occupational status. 
Eight participants had prior experience with strengths assessments or coaching, whereas 26 had no prior experience with either. 
\rev{Participants received 100 USD upon study completion. This amount was calculated based on an estimated participation time of four hours at 25 USD per hour, consistent with the university's standard compensation rates.}

\subsection{Study Conditions}

To investigate the effect of incorporating personal strengths into everyday activity suggestions, we randomly assigned participants to one of two conditions:

\begin{itemize}
\item \textbf{Strengths-Informed} ($N=17$): The system generated suggestions based on participants' \textit{self-described activities} and \textit{personal strengths}. Each suggestion displayed the relevant strength label.
\item \textbf{Activity-Specific} ($N=17$): The system generated suggestions based on participants' \textit{self-described activities} without using their personal strengths. No strength labels were displayed.
\end{itemize}

\begin{figure*}[h]
    \centering
    \includegraphics[width=0.8\linewidth]{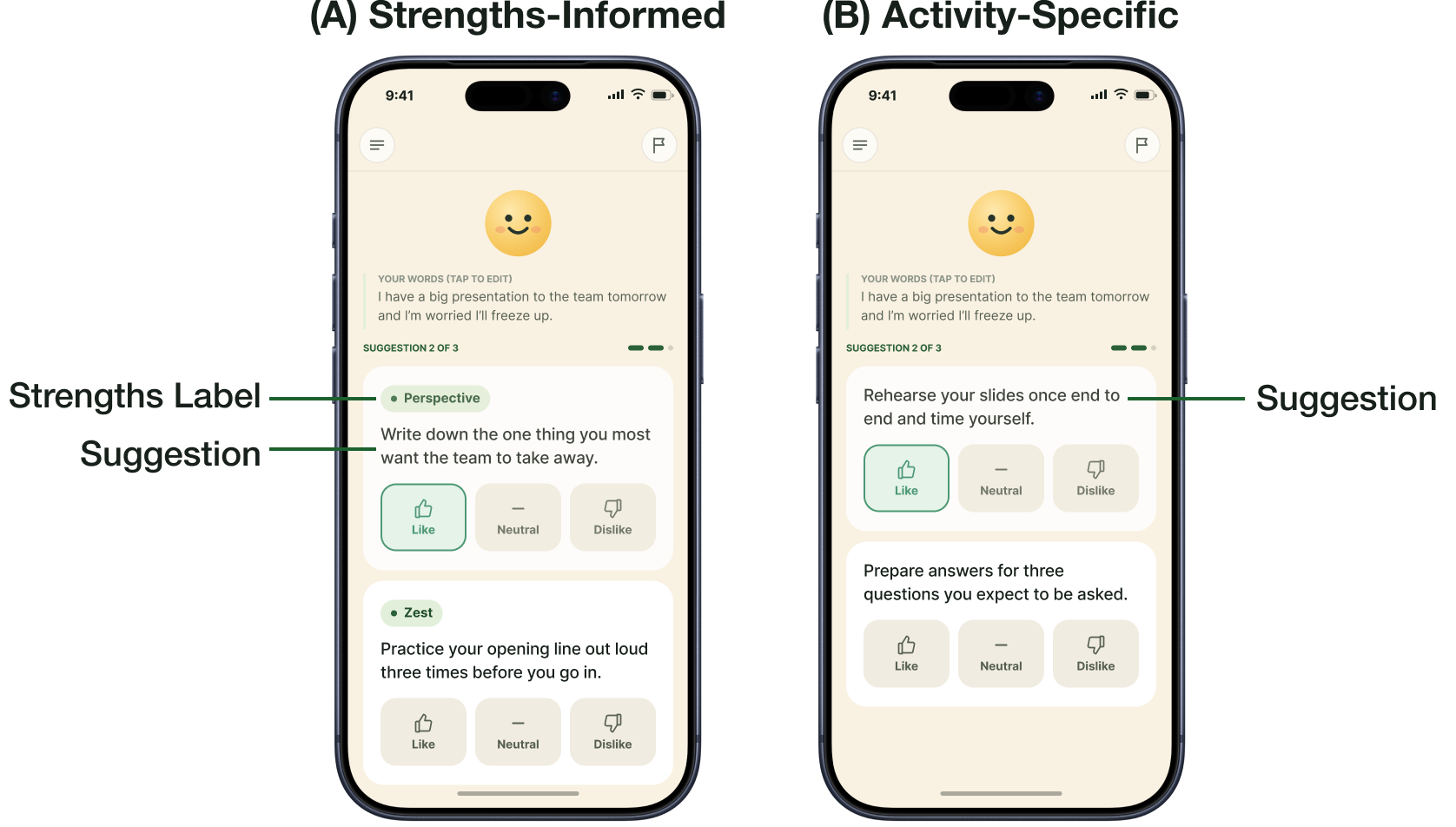}
    \caption{Example suggestions in the two study conditions. The conditions differed only in whether personal strengths were used to generate suggestions and displayed alongside them; all other system features and study procedures were held constant.}
    \label{fig:condition}
\end{figure*}

\aptLtoX{\begin{table*}[h]
    \centering
    \caption{\rev{Controlled and differing components across the two experimental conditions.}}
    \label{tab:condition_comparison}
    \small
    \renewcommand{\arraystretch}{1.3}
    \begin{tabular}{>{\raggedright\arraybackslash}p{0.13\linewidth} | >{\raggedright\arraybackslash}p{0.80\linewidth}}
        \toprule
        \rev{\textbf{Held Constant Across Conditions}} & \rev{\textbf{Study procedures:} Participants in both conditions completed the same procedure, including:} \\
        & \textbullet~\rev{cmpleted the VIA strengths survey and reviewed their personal strengths reports.} \\
        & \textbullet~\rev{completed psychological measures at three time points.} \\
        & \textbullet~\rev{were encouraged to use the system twice daily.} \\
        & \textbullet~\rev{participated in exit interviews.} \\
        & \rev{\textbf{Suggestion Linguistic Rules:} Both conditions shared the same linguistic rules in the suggestion generation prompts (Figure~\ref{fig:prompt_comparison}).} \\
        \hline
        \rev{\textbf{Differences}} & \rev{\textbf{The conditions differed in only two design features:}} \\
        & \textbullet~\rev{\textbf{Suggestion generation:} The strengths-informed condition incorporated strengths-specific guidance in the prompts, whereas the activity-specific condition did not.} \\
        & \textbullet~\rev{\textbf{Strengths labels:} The strengths-informed condition displayed the strengths labels, whereas the activity-specific condition did not.} \\
        \bottomrule
    \end{tabular}
\end{table*}}{\begin{table*}[h]
    \centering
    \caption{\rev{Controlled and differing components across the two experimental conditions.}}
    \label{tab:condition_comparison}
    \small
    \renewcommand{\arraystretch}{1.3}
    \begin{tabular}{p{0.13\linewidth} | p{0.80\linewidth}}
        \toprule
        \rev{\textbf{Held Constant\newline Across Conditions}} &
        \rev{\textbf{Study procedures:} Participants in both conditions completed the same procedure, including:}
        \begin{itemize}[leftmargin=1.8em, itemsep=2pt]
            \item \rev{completed the VIA strengths survey and reviewed their personal strengths reports.}
            \item \rev{completed psychological measures at three time points.}
            \item \rev{were encouraged to use the system twice daily.}
            \item \rev{participated in exit interviews.}
        \end{itemize}
        \par\medskip
        \rev{\textbf{Suggestion Linguistic Rules:} Both conditions shared the same linguistic rules in the suggestion generation prompts (Figure~\ref{fig:prompt_comparison}).} \\
        \midrule
        \rev{\textbf{Differences}} &
        \rev{\textbf{The conditions differed in only two design features:}}
        \begin{itemize}[leftmargin=1.8em, itemsep=2pt]
            \item \rev{\textbf{Suggestion generation:} The strengths-informed condition incorporated strengths-specific guidance in the prompts, whereas the activity-specific condition did not.}
            \item \rev{\textbf{Strengths labels:} The strengths-informed condition displayed the strengths labels, whereas the activity-specific condition did not.}
        \end{itemize} \\
        \bottomrule
    \end{tabular}
\end{table*}}

\begin{figure*}[h]
    \centering
    \includegraphics[width=1.0\linewidth]{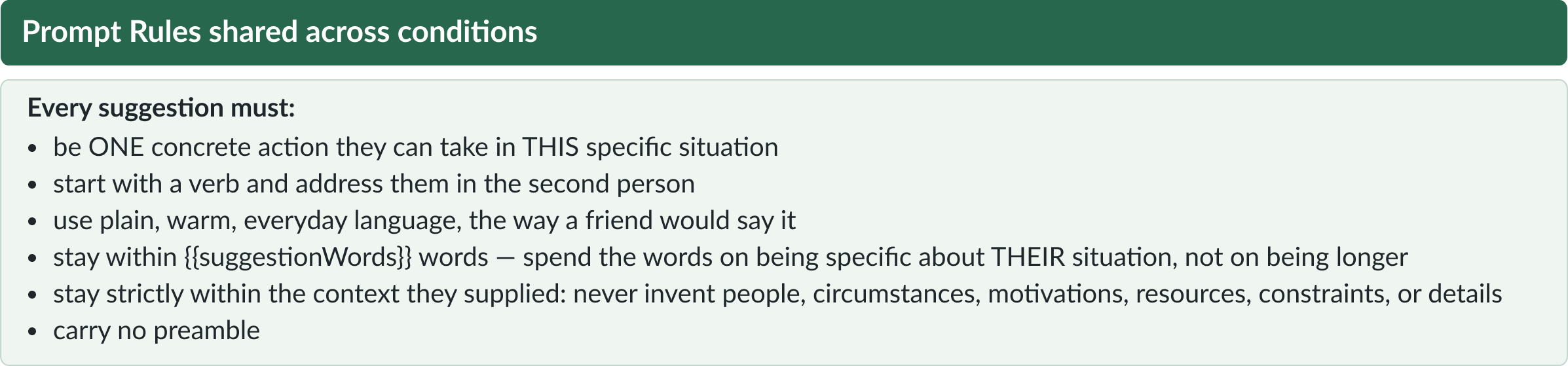}
    \caption{\rev{Suggestion generation rules for maintaining consistency in language style across study conditions.}}
    \label{fig:prompt_comparison}
\end{figure*}

Figure~\ref{fig:condition} illustrates the user interfaces and example suggestions for both conditions. 
\rev{As summarized in Table~\ref{tab:condition_comparison}, both conditions followed identical study procedures and system interaction flows and employed the same six linguistic rules for suggestion generation (Figure~\ref{fig:prompt_comparison}).
The conditions differed in only two aspects: (1) whether suggestion generation incorporated participants' personal strengths, and (2) whether strength labels were explicitly displayed.
Examples of interaction data from the field study and the full prompts are provided in Appendices~\ref{sec:interaction_examples} and~\ref{sec:system_prompts}, respectively.}

\subsection{Study Procedure}
The study was conducted remotely over two weeks. 
Participants were blinded to their assigned condition and received standardized instructions. 
\rev{To mitigate expectancy effects, we followed prior randomized studies~\cite{seligman2005positive}, informing participants that they would receive one of several versions of the application, not all of which were designed to influence the study outcomes.} 
Figure~\ref{fig:procedure} shows the study procedure, which consisted of four main components:

\begin{figure*} [h]
    \centering
    \includegraphics[width=0.87\linewidth]{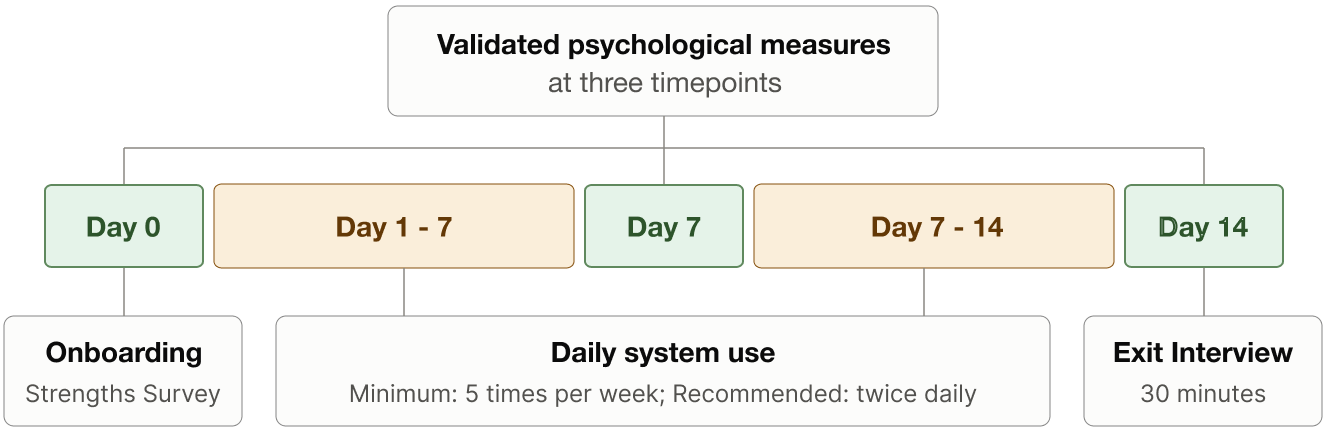}
    \caption{\rev{The study comprised four main components: psychological measures, onboarding, system use, and exit interviews.}}
    \label{fig:procedure}
\end{figure*}

\aptLtoX{\begin{table*}[h]
\centering
\caption{Overview of data collected during the study.}
\label{tab:data_collection}

\begin{tabular}{lll}
\toprule
\textbf{Data \& Timing} & \textbf{Data Collected} & \textbf{RQs} \\
\midrule
\textbf{Psychological measures} & Participants completed the following validated measures: & RQ1, RQ2 \\
\textit{Day 0, Day 7, and Day 14} & \textbullet~Strengths Knowledge Scale (SKS) \cite{govindji2007strengths} & \\
 & \textbullet~Strengths Use Scale (SUS) \cite{govindji2007strengths} & \\
 & \textbullet~General Self-Efficacy Scale (GSES-6) \cite{romppel2013short} & \\
 & \textbullet~Warwick--Edinburgh Mental Well-being Scale (WEMWBS) \cite{tennant2007warwick} & \\
\hline
\textbf{Behavioral data} & Participants' activity descriptions and responses to suggestions. & RQ3 \\
\textit{Throughout the study} & For each suggestion, the system recorded: & \\
 & \textbullet~Ratings for each suggestion (\textit{like}, \textit{neutral}, or \textit{dislike}) & \\
 & \textbullet~Self-reported completion of the suggested actions & \\
\hline
\textbf{Daily feedback} & Participants could optionally respond to the open-ended prompt: & RQ1--RQ4 \\
\textit{Daily, optional} & \textbullet~``\textit{Did the app affect your actions, thoughts, or feelings today?}'' & \\
\hline
\textbf{Post-study interviews} & Semi-structured interviews examined participants' experiences. & RQ1--RQ4 \\
\textit{End of study} & The interview protocol is provided in the supplementary materials. & \\
\bottomrule
\end{tabular}
\end{table*}}{\begin{table*}[h]
\caption{Overview of data collected during the study.}
\label{tab:data_collection}

\begin{tabularx}{\linewidth}
{>{\raggedright\arraybackslash}p{0.25\linewidth} X >{\raggedright\arraybackslash}p{0.12\linewidth}}
\toprule

\textbf{Data \& Timing} & \textbf{Data Collected} & \textbf{RQs} \\

\midrule
\addlinespace

\textbf{Psychological measures}
\newline
\textit{Day 0, Day 7, and Day 14}
&
Participants completed the following validated measures:
\begin{itemize}[leftmargin=*]
\item Strengths Knowledge Scale (SKS) \cite{govindji2007strengths}
\item Strengths Use Scale (SUS) \cite{govindji2007strengths}
\item General Self-Efficacy Scale (GSES-6) \cite{romppel2013short}
\item Warwick--Edinburgh Mental Well-being Scale (WEMWBS) \cite{tennant2007warwick}
\end{itemize}

&
RQ1, RQ2 \\

\addlinespace
\midrule
\addlinespace

\textbf{Behavioral data}
\newline
\textit{Throughout the study}
&
Participants' activity descriptions and responses to suggestions.
\newline
For each suggestion, the system recorded:
\begin{itemize}[leftmargin=*]
\item Ratings for each suggestion (\textit{like}, \textit{neutral}, or \textit{dislike})

\item Self-reported completion of the suggested actions
\end{itemize}
&
RQ3 \\

\addlinespace
\midrule
\addlinespace

\textbf{Daily feedback}
\newline
\textit{Daily, optional}
&
Participants could optionally respond to the open-ended prompt:
\begin{itemize}[leftmargin=*]
\item 
``\textit{Did the app affect your actions, thoughts, or feelings today?}''
\end{itemize}
&
RQ1--RQ4 \\

\addlinespace
\midrule
\addlinespace

\textbf{Post-study interviews}
\newline
\textit{End of study}
&
Semi-structured interviews examined participants' experiences. \newline The interview protocol is provided in the supplementary materials.
&
RQ1--RQ4 \\

\addlinespace
\bottomrule
\end{tabularx}

\end{table*}}

(1) \textbf{Psychological Measures (Day 0, Day 7, and Day 14)}: At three time points during the study, participants completed validated psychological measures assessing strengths knowledge and use \cite{govindji2007strengths}, self-efficacy \cite{romppel2013short}, and mental well-being \cite{tennant2007warwick}. These measures aimed to assess changes in psychological outcomes over time.

(2) \textbf{System Onboarding (Day 0)}: After completing the pre-study measures, participants in both conditions completed the VIA strengths survey \cite{peterson2006values}, reviewed their strengths report, and received a tutorial on how to use the system.

(3) \textbf{Daily System Use (Days 1--14)}: Participants used the system in their everyday lives for two weeks. They were required to complete at least five entries per week to ensure a minimum level of engagement. 
\rev{Consistent with the emphasis on daily practice in prior strengths intervention studies~\cite{seligman2005positive,proyer2015strengths,gander2024character}, we encouraged participants to use the system twice daily to explore strengths application across a range of everyday activities.}

(4) \textbf{Exit Interview (Day 14)}: After completing the post-study measures, participants participated in a 30-minute semi-structured interview conducted via Zoom. 
The interviews focused on participants' experiences with the system in relation to the four research questions. 
Two researchers conducted the interviews using a shared protocol to ensure consistency across participants. 
The interview protocol is provided in the supplementary materials.

\subsection{Data Collection and Analysis}
We collected four types of data during the study: (1) validated psychological measures, (2) in-app behavioral data, (3) optional daily feedback, and (4) exit interview transcripts. Table~\ref{tab:data_collection} summarizes these four data types and the research questions they address. We used a mixed-methods approach to analyze the collected data, as described below.

\subsubsection{\textbf{Psychological Measures}}
To assess psychological outcomes (RQ1--RQ2), we fit a separate linear mixed-effects model for each measure: $Y \sim \textit{Condition} * \textit{Time} + (1 \mid \textit{Participant})$. 
Each model included categorical fixed effects for \textit{Condition}, \textit{Time}, and their interaction, along with a participant-level random intercept. 
Our primary test was the \textit{Condition $\times$ Time} interaction, which assessed whether changes over time differed between conditions. 
For each measure, we conducted two prespecified contrasts comparing the conditions in their pre-to-mid and pre-to-post changes. 
We applied Holm corrections across the four omnibus interaction tests and, separately within each outcome, across the two contrasts. 
All tests were two-tailed with $\alpha = .05$, and effect sizes are reported with 95\% confidence intervals (CIs).

\subsubsection{\textbf{Behavioral Data}}
To characterize participants' suggestion engagement (RQ3), we examined two measures. 
The \textbf{like/neutral/dislike rate} was defined as the proportion of suggestions received that participants rated as like, neutral, or dislike, respectively. 
The \textbf{action completion rate} was defined as the proportion of suggested actions that participants reported completing among those they chose to act on.

\subsubsection{\textbf{Qualitative Analysis}}
We analyzed interview transcripts and daily feedback using thematic analysis \cite{braun2006using}. 
Two researchers collaboratively reviewed and coded an initial subset of the data to establish the analytic direction. One researcher then coded the remaining data, iteratively refining codes and developing candidate themes. 
Throughout the analysis, both researchers met regularly to discuss interpretations and refine the themes. 
This process resulted in a set of themes characterizing participants' experiences across the four research questions.

\subsection{Privacy and Ethical Considerations}
\rev{The study protocol was reviewed and approved by the university's Institutional Review Board (IRB). All participants provided informed consent for the collection and use of their data, including activity descriptions, for research purposes.} 
To protect their privacy, participants were instructed not to disclose any private or sensitive information they were uncomfortable sharing. 
All study data were securely stored on a private server accessible only to the research team, and all data reported in this paper were anonymized to prevent participant identification.



\section{Field Study Results}
Overall, 17 participants in the strengths-informed condition completed 382 entries (22.5 entries per participant), 
while 17 participants in the activity-specific condition completed 403 entries (23.7 entries per participant). 
\rev{System usage frequency was comparable across the two conditions, with participants in both conditions generally following our recommendation to use the system twice daily.} 
In the following sections, we present the results organized around the four research questions.

\subsection{RQ1 Findings: Strengths Knowledge and Use}
Participants in the strengths-informed condition showed greater improvements in strengths knowledge and use than those in the activity-specific condition. 
Qualitative findings further suggested that participants became more aware of their strengths and more intentional in applying them in daily life. 
Detailed results are presented below.

\subsubsection{{\textbf{Quantitative Results}}}

\textbf{The strengths-informed condition showed greater increases in strengths knowledge and use than the activity-specific condition.} Table~\ref{tab:interaction_test} summarizes the mixed-effects model results. Significant condition-by-time interactions were observed for both strengths knowledge ($F(2, 64.0) = 4.72$, $p_{\mathrm{Holm}} = .018$, $d = 0.53$) and strengths use ($F(2, 64.0) = 13.36$, $p_{\mathrm{Holm}} < .001$, $d = 0.85$), indicating that changes over time differed significantly between conditions.

\begin{table*}[h]
\centering
\caption{\textbf{Condition $\times$ Time interaction test results}. $p_{\mathrm{Holm}}$ values are Holm-corrected across the four outcomes.}
\label{tab:interaction_test}
\small
\renewcommand{\arraystretch}{1.2}
\begin{tabular}{lcccc}
\toprule
\textbf{Measure} & $\boldsymbol{F}$ & $\boldsymbol{p_{\mathrm{raw}}}$ & $\boldsymbol{p_{\mathrm{Holm}}}$ & \textbf{Significance} \\
\midrule
\textbf{Strengths Knowledge} & $F(2, 64.0) = 4.72$ & 0.0123 & 0.0181 & $^{\boldsymbol{*}}$ \\
\textbf{Strengths Use} & $F(2, 64.0) = 13.36$ & $<0.0001$ & $<0.0001$ & $^{\boldsymbol{***}}$ \\
\textbf{Self-Efficacy} & $F(2, 64.0) = 7.22$ & 0.0015 & 0.0045 & $^{\boldsymbol{**}}$ \\
\textbf{Mental Well-being} & $F(2, 64.0) = 5.07$ & 0.0091 & 0.0181 & $^{\boldsymbol{*}}$ \\
\bottomrule
\end{tabular}
\end{table*}

\begin{figure*}[h]
    \centering
    \includegraphics[width=0.875\linewidth]{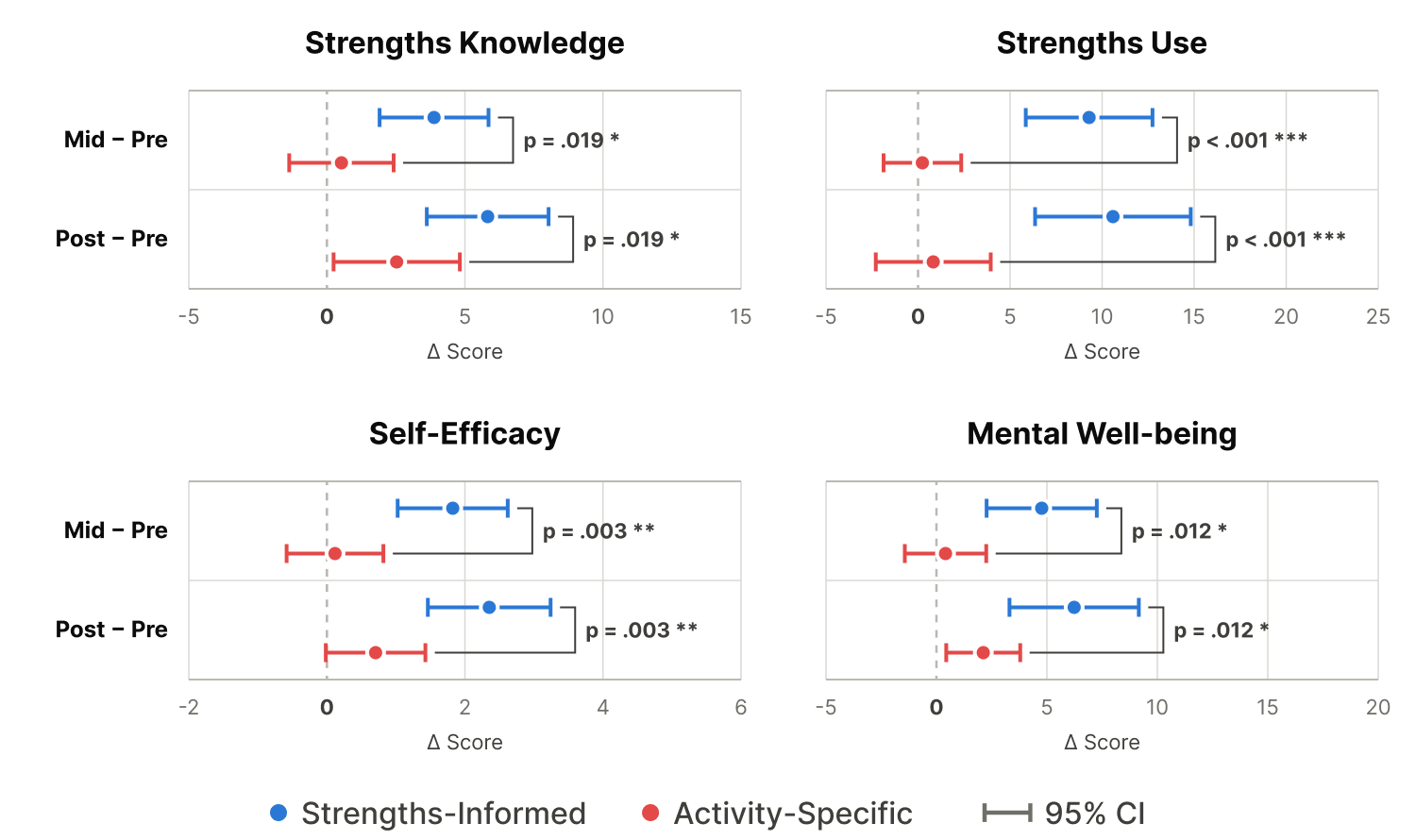}
    \caption{{\textbf{Follow-up contrast results}. The $p$ values are Holm-corrected within each measure, across its two contrasts. }}
    \label{fig:results_contrast}
\end{figure*}

\textbf{Between-condition differences in change emerged by Week 1 and remained evident at Week 2.} Table~\ref{tab:contrast_prepost} and Figure~\ref{fig:results_contrast} present contrasts comparing changes between conditions. From baseline to Week 1, participants in the strengths-informed condition showed significantly greater increases than those in the activity-specific condition in both strengths knowledge ($p_{\mathrm{Holm}} = .019$, $d = 0.54$) and strengths use ($p_{\mathrm{Holm}} < .001$, $d = 0.79$). The same pattern was observed from baseline to Week 2, with significantly greater increases in the strengths-informed condition for both strengths knowledge ($p_{\mathrm{Holm}} = .019$, $d = 0.53$) and strengths use ($p_{\mathrm{Holm}} < .001$, $d = 0.85$). Together, these findings indicate that the differential gains emerged during the first week and remained evident at the end of Week 2.

\textbf{Within the strengths-informed condition, the observed improvements occurred primarily in the first week.} As shown in Figure~\ref{fig:results_over_time}, the baseline-to-Week 1 increase accounted for 67\% of the total baseline-to-Week 2 improvement in strengths knowledge and 88\% of the corresponding improvement in strengths use. These patterns suggest that a substantial proportion of the overall improvement occurred during the initial week of the study.

\subsubsection{{\textbf{Qualitative Findings}}}\label{sec:RQ1_qualitative}
Participants' feedback highlighted four ways in which \sys{} supported their strengths knowledge and use. 
First, twelve participants reported \textbf{recognizing personal strengths in their everyday actions}. 
As A11 explained, ``\textit{It was just extremely helpful to be able to see that even doing a kindness for myself is a strength, and that would help push me in the direction I want to go.}'' 
Second, nine participants described \textbf{discovering creative ways to apply their strengths in daily life}. 
For example, A07 noted, ``\textit{It has helped me be more creative in the ways that I express love and to form closer connections with people.}'' 
Third, five participants reported \textbf{using their strengths to develop personalized strategies for addressing challenges}. 
As A16 noted, ``\textit{It gives me solutions to some problems and they are solutions that are kind of within my reach and I'm able to personalize them to incorporate my strengths.}'' 
Finally, five participants described \textbf{reframing difficult situations in more actionable ways}. 
For example, A17 explained, ``\textit{The advice about approaching this new difficult task as a dedicated learning opportunity instead of as a test of my current knowledge was actually really helpful.}'' 
Similarly, A11 noted, ``\textit{It helped me to identify actual actions that can bring about something positive rather than mulling over everything that can go wrong.}'' 

Collectively, these findings suggest that strengths-informed suggestions helped participants recognize their strengths in everyday experiences, broaden how they could apply them, and identify concrete strategies for navigating challenges.

\subsection{RQ2 Findings: Self-Efficacy and Mental Well-Being}
Participants in the strengths-informed condition showed greater increases in perceived self-efficacy and mental well-being than those in the activity-specific condition. Qualitative findings further indicated that participants associated the strengths-informed suggestions with improved confidence, motivation, enjoyment, and fulfillment in daily life.

\subsubsection{{\textbf{Quantitative Results}}}
\textbf{The strengths-informed condition showed greater increases in self-efficacy and mental well-being than the activity-specific condition.} Significant condition-by-time interactions were observed for self-efficacy ($F(2, 64.0) = 7.22$, $p_{\mathrm{Holm}} = .004$, $d = 0.80$) and mental well-being ($F(2, 64.0) = 5.07$, $p_{\mathrm{Holm}} = .018$, $d = 0.51$), indicating that changes over time differed significantly between the two conditions.

\textbf{Between-condition differences in change were evident by Week 1 and remained evident at Week 2.} From baseline to Week 1, participants in the strengths-informed condition showed greater increases than those in the activity-specific condition in self-efficacy ($b = 1.71$, $t(64.0) = 3.35$, $p_{\mathrm{Holm}} = .003$, $d = 0.83$) and mental well-being ($b = 4.35$, $t(64.0) = 2.83$, $p_{\mathrm{Holm}} = .012$, $d = 0.54$). These between-condition differences remained evident at Week 2. Relative to baseline, participants in the strengths-informed condition showed greater increases in self-efficacy ($b = 1.65$, $t(64.0) = 3.23$, $p_{\mathrm{Holm}} = .003$, $d = 0.80$) and mental well-being ($b = 4.12$, $t(64.0) = 2.68$, $p_{\mathrm{Holm}} = .012$, $d = 0.51$). These findings indicate that the differences were already evident by the first week.

\textbf{Within the strengths-informed condition, improvements occurred primarily during the first week.} The baseline-to-Week 1 increase accounted for 78\% of the total baseline-to-Week 2 improvement in self-efficacy and 76\% of the corresponding improvement in mental well-being. These results suggest that most of the improvement in both outcomes occurred during the first week.

\subsubsection{{\textbf{Qualitative Findings}}}\label{sec:RQ2_qualitative}

\textbf{Participants reported that strengths-informed suggestions increased confidence in three key ways.} 
First, eight participants reported that strengths-informed suggestions helped them recognize and trust their own abilities. 
As A05 noted, ``\textit{I felt more confident because I had it confirmed to me that, these are my strengths, and I'm good at using them.}'' 
Second, seven participants reported a stronger sense that challenges were manageable. 
As A04 explained, ``\textit{There's always going to be stress. There's always going to be something that is on your plate. The app has given me that knowledge that everything is figure-out-able. Even when you don't think there is a way, there's always a way.}'' 
Furthermore, seven participants described confidence developing through repeated successful completion of daily activities. A08 reflected, ``\textit{The app helped to build my confidence over time more so than just in the moment, because it created that pattern of successfully completing tasks.}'' 
Together, these accounts suggest that the system supported self-efficacy by reinforcing participants' confidence in their abilities to navigate daily tasks and challenges.

\textbf{Participants associated strengths-informed suggestions with motivation, enjoyment, and fulfillment.} 
Nine participants reported greater motivation to engage in activities aligned with their strengths. 
As A08 noted, ``\textit{When it's giving suggestions that are more geared to my strengths, I'm more likely to do that task and achieve that task.}'' 
Similarly, A01 described how strengths-informed suggestions could make activities feel more enjoyable: ``\textit{It highlights certain ways in which I could do things in a way that's more enjoyable for me.}'' 
Four participants also reflected on how applying their strengths could enhance their sense of agency and fulfillment. 
As A07 explained, ``\textit{It made me think about strengths in ways that I wouldn't have otherwise. What can I do that's going to make me feel more fulfilled? What are areas of my life where I have more agency? I'm doing things that are going to make me feel more whole as a person.}'' 
Collectively, these findings suggest that a strengths-informed perspective supported participants in identifying more enjoyable ways to engage in everyday life, while also prompting reflection on agency and personal fulfillment.

\subsection{RQ3 Findings: Engagement with Suggestions}
Based on behavioral data and qualitative feedback, we examine participants' engagement with \sys{}'s provided suggestions in three aspects: (1) suggestion ratings, (2) reasons for liking or disliking suggestions, and (3) action completion rates.

\begin{figure*}[h]
    \centering
    \includegraphics[width=1.0\linewidth]{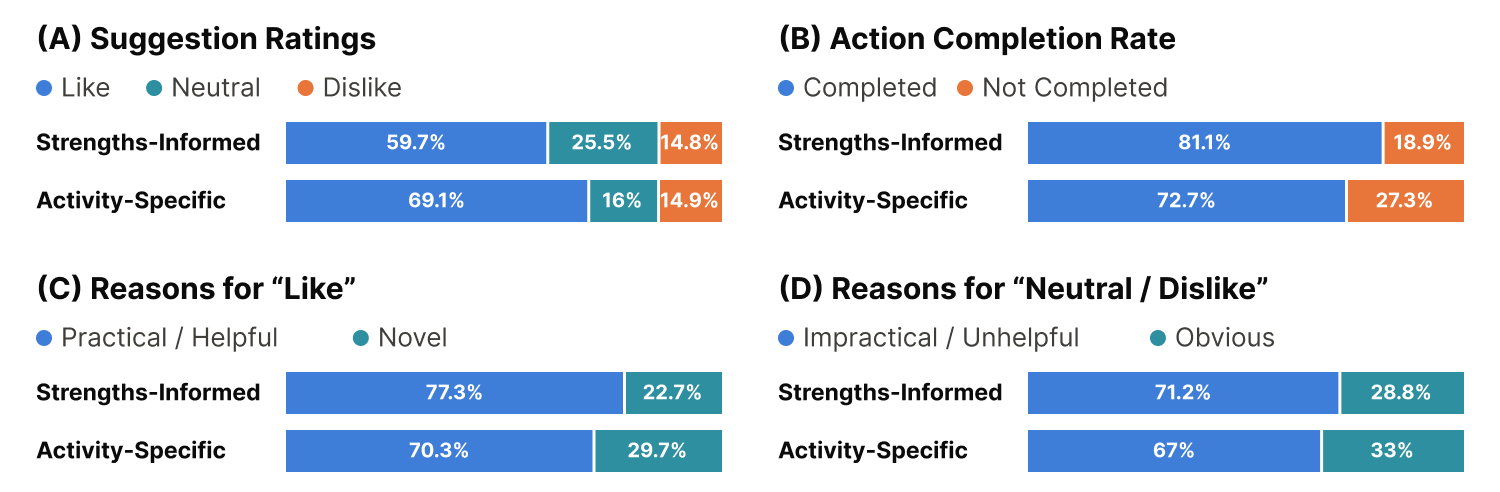}
    \caption{Distributions of participants’ responses to suggestions. (A) Suggestion ratings. (B) Action completion rates. (C) Reasons for liking suggestions. (D) Reasons for neutral or negative ratings of suggestions.}
    \label{fig:results_behavior_data}
\end{figure*}

\subsubsection{\textbf{Suggestion Ratings}}\label{sec:RQ3_mismatch}
{To assess suggestion acceptability, we examined the proportion of entries containing at least one liked suggestion. This rate was 85.6\% in the strengths-informed condition and 91.1\% in the activity-specific condition, suggesting that participants generally found at least one liked option in both conditions.} 
At the suggestion level, participants rated 1,144 suggestions in the strengths-informed condition and 1,191 suggestions in the activity-specific condition\footnote{Two suggestions in the strengths-informed condition and 18 in the activity-specific condition were unrated and thus excluded from the analysis.}. 
Figure~\ref{fig:results_behavior_data}A shows participants' ratings of the suggestions. 
The like/neutral/dislike rate for strengths-informed suggestions was 59.7\%/25.5\%/14.8\%, compared with 69.1\%/16.0\%/14.9\% for activity-specific suggestions. 
Participants' feedback revealed two challenges specific to strengths-informed suggestions that help explain their lower like rate: (1) strength--situation mismatch and (2) repetition over time.

\textbf{First, the selected strengths did not always align with users' situational needs.} 
Thirteen participants noted instances in which the strength used to inform a suggestion did not match what they needed in the moment. 
For example, after A17 entered ``\textit{The goal for today is to go for a walk and then go on a run}'' into \sys{},
the app generated a suggestion based on one of her strengths: ``\textit{[Prudence] Decide on a specific cutoff time for your morning exercise}.'' 
However, her immediate need was to initiate exercise rather than decide when to stop. 
This example illustrates a strength--situation mismatch: although the suggestion drew on her strengths, that strength was not well suited to the situation. This finding highlights the importance of selecting strengths that align with users' situational needs.

\textbf{Second, prioritizing top-ranked strengths could reduce suggestion diversity over time.} 
Nine participants observed that suggestions drawing on the same strengths began to feel redundant. 
As A08 noted, ``\textit{It's getting a little bit repetitive over time, ... [they] are feeding it off of the same strengths over and over}.'' 
Because the system repeatedly drew on the same small set of top-ranked strengths, its suggestions could become less varied across interactions. 
This highlights the need to incorporate a broader range of strengths, as discussed further in Section~\ref{sec:implications}.

\subsubsection{\textbf{Reasons for Liking or Disliking Suggestions}}
Figures~\ref{fig:results_behavior_data}C and \ref{fig:results_behavior_data}D show participants' reasons for liking or disliking the suggestions. The most common reason for liking a suggestion was that it was practical and helpful, followed by novelty. Our qualitative analysis provides further insight into these ratings.

\textbf{Participants liked suggestions for three primary reasons}: (1) they aligned with their immediate needs, (2) they were readily actionable with minimal additional effort, and (3) they introduced novel perspectives. 
First, nine participants valued suggestions that \textbf{aligned with their goals} and could have an immediate positive impact. For example, A10 liked a suggestion that ``\textit{helped me with what my goals are},'' while A07 appreciated that ``\textit{it was something that was positive for me to do}.'' 
Second, five participants valued suggestions that were \textbf{easy to implement} without requiring substantial additional time or effort. As A09 noted, ``\textit{I like suggestions that were actionable, like, I could do it right then}.'' Similarly, A04 appreciated suggestions that they could ``\textit{work through on the fly and not take any more time out of my day}.'' 
Third, nine participants valued suggestions that \textbf{introduced novel perspectives} they had not previously considered. As A01 noted, ``\textit{I liked the fresh perspective on ways of approaching a given task.}''

\textbf{In contrast, participants most often disliked suggestions that did not address their situational needs or fit within practical constraints.} 
For example, A16 explained, ``\textit{Sometimes the suggestions would be like, oh, talk to your boss in a meeting or a formal setting, but I work as a babysitter with my boss in the house, so that would not really apply to me}.'' 
Similarly, A04 noted, ``\textit{When I would dislike a suggestion, it would just be that it's not applicable to my life right now, or to my day-to-day function.}'' 
A08 likewise described disliking suggestions that seemed useful in principle but did not align with the task at hand: ``\textit{This is a good suggestion in theory, but it doesn't fit the parameters of the specific task I'm trying to do}.'' 
Together, these findings underscore the importance of tailoring suggestions to users' situational needs and practical constraints, which we discuss further in Section~\ref{sec:implications}.

\subsubsection{\textbf{Action Completion Rate}} 
Figure~\ref{fig:results_behavior_data}B summarizes participants' action completion rates. Among the suggestions participants chose to act on, 81.1\% were completed in the strengths-informed condition, compared with 72.7\% in the activity-specific condition. 
Ease of implementation was a primary factor shaping follow-through. 
Participants reported acting on suggestions that were ``\textit{easy enough to implement}'' (A07), 
while being less likely to complete those that ``\textit{take a really long time}'' (A13). 
These findings echoed participants' reasons for liking suggestions: suggestions were more likely to be completed when they were immediately actionable and required minimal additional effort.

\subsection{RQ4 Findings: Directions for Improvement}
Overall, participants found \sys{} easy to use in everyday life, describing it as ``\textit{very simple and very straight to the point}'' (A16) and flexible enough that ``\textit{I can like fit this app into random corners of my day}'' (A08). 
This ease of use was also reflected in participants' consistent use of the system across conditions. Participants created an average of 1.61 entries per day ($SD = 0.32$) in the strengths-informed condition and 1.70 entries per day ($SD = 0.33$) in the activity-specific condition. 
\todo{The average interaction duration per entry, measured from the onset of voice input to the completion of the suggestion rating, was 1.68 minutes ($SD = 0.74$) in the strengths-informed condition and 1.40 minutes ($SD = 0.76$) in the activity-specific condition. These relatively short interaction durations align with our design goal of facilitating lightweight interactions that could be readily integrated into participants' daily lives.} 
At the same time, participants hoped that \sys{} could provide more personalized support for applying personal strengths in daily life. Their feedback highlighted five main directions for how \sys{}'s approach can be improved.

First, participants wanted \sys{} to \textbf{support the development of lower-ranked strengths}. 
Five participants wanted \sys{} to help them develop strengths they used less often. As A05 noted, ``\textit{I wish that it was giving me more suggestions about how I could use the strengths that I'm not as good at.}'' Similarly, A09 suggested that the system could provide coaching such as, ``\textit{maybe you're relatively weak in this [strength] category, but I think this could help you out with it}.'' 
Second, participants wanted to \textbf{explore situations from the perspectives of different strengths}. 
Six participants expressed interest in seeing how additional strengths might apply to their current situation. 
For example, A06 noted, ``\textit{I would be interested in seeing other strengths' point of views, like, the other suggestions that would have come out from it.}'' 

Third, participants wanted to \textbf{track strengths use over time}. 
Four participants expressed interest in longitudinal feedback on how they applied different strengths. A03, for example, envisioned ``\textit{a chart of how much you're using your different strengths}.'' 
Such tracking could help users recognize patterns in their strengths use over time. 
Fourth, participants wanted \sys{} to \textbf{learn from their preferences and contexts}. 
Nine participants suggested that the system could adapt suggestions based on their feedback and context. For example, A01 proposed that the system learn from users' suggestion ratings, while A13 wanted to iteratively provide more context through multi-round interactions. 
Finally, participants emphasized the importance of \textbf{reminding users to seek human support when appropriate}. 
As A08 reflected, ``\textit{Every so often, [the app] would tell me to talk to a friend, and that was nice. I think that is a good thing that AI in general is bad at, reminding people that the outside world does exist.}'' This suggests that \sys{} could deliberately recognize situations in which interpersonal support may be valuable and encourage users to seek human help.



\section{Discussion}
In this section, we discuss the main findings and implications of our study.
First, we examine the psychological benefits of strengths-informed suggestions (Section~\ref{sec:summary_of_findings}).
Second, we discuss design considerations for situated strengths exploration (Section~\ref{sec:improvement}).
Third, we explore broader design implications for strengths-based support and mental well-being technologies (Sections~\ref{sec:implications}--\ref{sec:implication_mental_wellbeing}).
Finally, we outline limitations and future work (Section~\ref{sec:limitations}).

\subsection{{Psychological Benefits of Strengths-Informed Suggestions}}\label{sec:summary_of_findings}
In the field study, strengths-informed suggestions produced greater improvements than activity-specific suggestions in strengths knowledge ($p<.05$), strengths use ($p<.001$), self-efficacy ($p<.01$), and mental well-being ($p<.05$). 
While prior strengths-intervention research has established the psychological benefits of intentionally applying personal strengths in daily life~\cite{mental_well_being,van2019strengthening,toback2016outcomes,atanasova2025effects}, our findings extend this line of work by demonstrating that such benefits can be achieved through brief, situated interactions embedded in everyday activities. 
Notably, differences between conditions emerged within the first week, consistent with prior research showing that even one-week strengths-based interventions can produce measurable changes in psychological outcomes \cite{seligman2005positive,proyer2015strengths}. In our study, however, gains were smaller during the second week. One possible explanation is that participants approached a short-term ceiling on the measured outcomes. Another is that the suggestion mechanism prioritized participants' top strengths, which may have made suggestions increasingly repetitive over time (Section~\ref{sec:RQ3_mismatch}). Future work could examine whether incorporating a broader range of strengths (e.g., balancing top strengths with lower-ranked strengths \cite{proyer2015strengths}) can further improve long-term psychological outcomes.

\subsection{\rev{Supporting Situated Strengths Exploration}}\label{sec:improvement}
\rev{Through RQ3, we found that participants often prioritized their immediate needs and situational constraints (Section~\ref{sec:RQ3_mismatch}). This may partly explain the lower like rate in the strengths-informed condition compared to the activity-specific condition. While activity-specific suggestions can focus directly on the activity at hand, strengths-informed suggestions need to balance three considerations: strengths prominence, situational relevance, and novelty of perspectives. This may lead to the selection of less suitable strengths or suggestions that sacrifice practical relevance for novelty. This highlights a potential tension between addressing immediate needs and encouraging strengths exploration.} 
\rev{Similar trade-offs arise in strengths-based coaching~\cite{niemiec2018character,niemiec2021practice}. Yet, while coaching sessions provide dedicated space for exploration and reflection, everyday activities often demand immediate practicality. Rather than assigning fixed weights to these considerations, future systems could dynamically adjust their importance based on individuals' preferences and stages of exploration. For instance, systems could initially prioritize situational relevance while allowing individuals to iteratively explore alternative ways of applying their strengths, leveraging their feedback to personalize the weights over time~\cite{xu2025danmua11y,xu2025branch}. Such an adaptive approach could better accommodate immediate practical needs while preserving opportunities for strengths exploration.}

\subsection{Implications for Strengths-Based Systems}\label{sec:implications}

Based on our findings, we identify four implications for strengths-based systems that support people in developing and applying their strengths in everyday life.

\textbf{(I1) Tailoring Strengths-Informed Suggestions to Situational Needs and Practical Context.}
Participants evaluated suggestions largely by how well they fit their immediate needs and circumstances. Future systems should therefore consider not only users' strengths but also relevant situational constraints. Future systems could use structured questions to help users articulate their needs \cite{michelle2026breaking}, support iterative clarification of intentions \cite{zhang2025neurosync}, or incorporate everyday sensing \cite{fang2025mirai,cho2025persistent} in privacy-preserving ways to further adapt suggestions to practical context.

\textbf{(I2) Incorporating a Wider Range of Strengths to Facilitate Balanced Strengths Development.}
Our system prioritizes highly ranked strengths, consistent with common strengths-based intervention practices (e.g., \cite{niemiec2018character,seligman2005positive}). However, participants also wanted to view situations through different strengths, develop lower-ranked strengths, and reflect on their strengths use over time. Future systems could therefore surface a broader range of strengths when appropriate, supporting both the use of prominent strengths and the development of less frequently used ones.

\textbf{(I3) Supporting Adaptive Agency in Exploring Different Suggestions.}
Participants valued choosing among suggestions because this preserved their role in critically evaluating what fit their situation. Even when they did not prefer a suggestion, they often valued the alternative perspective it offered. Future systems should therefore preserve user agency by presenting multiple options and enabling exploration of additional strengths or perspectives.

\textbf{(I4) Acting as a Lightweight Strengths-Based Reminder While Maintaining Emotional Distance.}
Participants valued \sys{} primarily as a source of concise suggestions that reminded them of their own strengths, rather than as a system for relational support. 
Several participants also emphasized that the system should prompt them to seek human support when appropriate. Strengths-based systems should therefore function as lightweight reminders that help people recall and apply their strengths rather than as substitutes for human support.

\subsection{\rev{Broader Implications for Mental Well-Being Technologies}}\label{sec:implication_mental_wellbeing}

\rev{Our findings offer broader insights into the design of mental well-being technologies in three areas: 
(1) translating reflective insights into action, 
(2) personalizing support through strengths profiles, and 
(3) embedding psychological practices into everyday activities.}

\subsubsection{\rev{\textbf{Translating Reflective Insights into Prospective Action.}}}
\rev{Personal strengths represent a form of \textit{reflective insight} into what one naturally does well~\cite{niemiec2018character}. Our findings illustrate how helping individuals translate such abstract self-knowledge into concrete actions can support them in navigating everyday challenges.
This approach has broader implications for self-reflective technologies that facilitate reflection on meaningful experiences \cite{xu2024memory,xu_remiassist}, such as moments of pride~\cite{chi25_journeys_to_past} and everyday accomplishments~\cite{everyday-success-chi20}.
Future systems could help individuals draw on insights from these experiences when encountering new challenges. For example, a system could resurface a previously successful strategy and suggest how to adapt it to the current situation. This could extend the role of self-reflective technologies from facilitating retrospective understanding to supporting prospective action.}

\subsubsection{\rev{\textbf{Personalizing Mental Well-Being Support through Strengths Profiles.}}}

\rev{Our findings with \sys{} suggest that strengths profiles can serve as a basis for personalizing support for strengths awareness and psychological well-being.}
\rev{More broadly, strengths profiles could offer a lightweight approach to personalizing mental well-being technologies by foregrounding individuals' existing psychological resources.
For example, drawing on Mindfulness-Based Strengths Practice (MBSP)~\cite{young2016mindfulness}, mindfulness technologies could tailor exercises to help individuals notice and appreciate their strengths in everyday experiences. Similarly, stress management technologies~\cite{tong2023just} could support individuals in drawing on their strengths as personal resources for coping with challenges. A promising direction for future work is to investigate how strengths profiles can inform different forms of personalized support while maintaining alignment with the theoretical foundations of the respective psychological practices.}

\subsubsection{\rev{\textbf{Embedding Psychological Practices into Everyday Activities.}}}

\rev{While conventional strengths coaching involves time-intensive sessions of iterative discussion and reflection \cite{niemiec2018character,niemiec2024coaching,duan2019examining}, \sys{} demonstrates a lightweight intervention format that embeds strengths exploration into everyday activities through brief, situated interactions. This approach highlights broader opportunities for integrating psychological practices into everyday life. 
For example, systems drawing on cognitive behavioral techniques could offer AI-generated alternative perspectives~\cite{sharma2024facilitating,fang2025leveraging} to facilitate cognitive reframing during everyday setbacks. 
Similarly, systems drawing on savoring practices~\cite{resonance_ah25} could offer situated prompts to help individuals attend to and appreciate positive moments in everyday life. 
Translating psychological practices into lightweight, situated interactions raises two key challenges: how to preserve their intended psychological benefits and how to scaffold engagement without substituting for individuals' own reflective processes and judgment~\cite{song2025exploreself}. The latter is particularly important given the situated and subjective nature of engagement with psychological practices, as illustrated by our RQ3 findings.}

\subsection{Limitations and Future Work}\label{sec:limitations}
We discuss limitations and future directions in two areas: (1) the scope of \sys{} and (2) the user study.

\subsubsection{\textbf{Scope of \sys{}}}
\sys{} focuses on helping young adults apply their personal character strengths to upcoming activities. Future work could extend this scope in several directions. First, beyond supporting future strength use, systems could help users reflect on how they applied strengths in past experiences \cite{everyday-success-chi20,personas-strengths-chi2026}. 
Second, while \sys{} emphasizes users' top-ranked strengths, future systems could also support the development of less prominent strengths \cite{proyer2015strengths}. 
Third, while our work focuses on character strengths due to their established research foundation \cite{peterson2006values}, future work could explore other strengths frameworks (e.g., CliftonStrengths). 
\rev{Fourth, while \sys{} currently relies on active user input, future systems could leverage context-aware activity tracking~\cite{cps4all,cho2025persistent} and wearable computing~\cite{wearable_ai_break,regular_uist26} to deliver proactive, just-in-time adaptive interventions~\cite{nahum2016just}.} 
Finally, future systems could further personalize suggestions based on users' preferences and interaction histories.

\subsubsection{\textbf{Limitations of the User Study}}
Our user study has several limitations. 
First, the relatively small sample size may limit statistical power, motivating validation with large-scale samples. 
Second, the sample was skewed toward female participants, potentially reflecting gender differences in the tendency to record daily activities \cite{thompson1982diary}. Future studies should recruit more gender-balanced samples to assess the robustness of our findings. 
Third, because the two-week field study examined participants' use of \sys{} in everyday life, situational and contextual factors could not be fully controlled. 
Fourth, the two-week duration was insufficient to capture longer-term effects. Longer-term longitudinal studies could examine the durability of these effects. 
\rev{Additionally, following established randomized trial designs~\cite{seligman2005positive}, we administered the same assessment instruments across conditions to minimize the influence of instrument-induced priming on between-condition comparisons. Yet, potential interactions between priming and the intervention cannot be ruled out. Future work could examine such interactions using a Solomon four-group design~\cite{mccambridge2011can}.}



\section{Conclusion}
We presented \sys{}, a system that supports young adults in exploring how to apply their personal strengths to everyday activities through strengths-informed suggestions. 
In a two-week field study, we found that using \sys{} significantly improved participants' strengths knowledge, strengths use, self-efficacy, and mental well-being. 
Participants also reported intentionally drawing on their strengths to navigate challenges and reframe difficult situations. 
Suggestion analyses highlight the importance of tailoring strengths-based support to users’ situational needs and practical contexts. 
Together, these findings demonstrate the potential of interactive systems to support strengths use in daily life while emphasizing the value of context-sensitive and actionable guidance. We hope this work inspires future research on digital technologies that help people recognize and apply their strengths in daily life.


\begin{acks}
The authors thank all participants for their support throughout the studies and the reviewers for their constructive feedback. 
We also thank Yuling Sun, Xiaofu Jin, Xiyu Fu, Zi Qi Liow, and Hyungwoon Lee for their valuable comments on the manuscript.
\end{acks}

\bibliographystyle{ACM-Reference-Format}
\bibliography{references}


\appendix
\onecolumn


\newpage
\section{Statistical Details}
This section provides additional statistical details for the psychological outcome measures. 

\begin{table}[!h]
\centering
\caption{\textbf{Follow-up contrast results}. $p_{\mathrm{Holm}}$ values are Holm-corrected within each measure, across its two contrasts, and intervals represent 95\% confidence intervals for the effect size $d$. * indicates $p_{\mathrm{Holm}}<.05$, ** indicates $p_{\mathrm{Holm}}<.01$, and *** indicates $p_{\mathrm{Holm}}<.001$.}
\label{tab:contrast_prepost}
\small
\renewcommand{\arraystretch}{1.2}
\begin{tabular}{llccccccc}
\toprule
\textbf{Measure} & \textbf{Contrast} & $\boldsymbol{b}$ & $\boldsymbol{t}$ & $\boldsymbol{d}$ & \textbf{95\% CI} & $\boldsymbol{p_{\mathrm{raw}}}$ & $\boldsymbol{p_{\mathrm{Holm}}}$ & \textbf{Sig.} \\
\midrule
\textbf{Strengths Knowledge}
 & Mid--Pre & 3.35 & $t(64.0) = 2.68$ & 0.54 & [0.14, 0.95] & 0.0093 & 0.0185 & $^{\boldsymbol{*}}$ \\
 & Post--Pre & 3.29 & $t(64.0) = 2.64$ & 0.53 & [0.13, 0.94] & 0.0105 & 0.0185 & $^{\boldsymbol{*}}$ \\
\midrule
\textbf{Strengths Use}
 & Mid--Pre & 9.06 & $t(64.0) = 4.30$ & 0.79 & [0.42, 1.16] & $<0.0001$ & $<0.0001$ & $^{\boldsymbol{***}}$ \\
 & Post--Pre & 9.76 & $t(64.0) = 4.63$ & 0.85 & [0.48, 1.22] & $<0.0001$ & $<0.0001$ & $^{\boldsymbol{***}}$ \\
\midrule
\textbf{Self-Efficacy}
 & Mid--Pre & 1.71 & $t(64.0) = 3.35$ & 0.83 & [0.33, 1.32] & 0.0014 & 0.0027 & $^{\boldsymbol{**}}$ \\
 & Post--Pre & 1.65 & $t(64.0) = 3.23$ & 0.80 & [0.30, 1.29] & 0.0019 & 0.0027 & $^{\boldsymbol{**}}$ \\
\midrule
\textbf{Mental Well-being}
 & Mid--Pre & 4.35 & $t(64.0) = 2.83$ & 0.54 & [0.16, 0.91] & 0.0062 & 0.0124 & $^{\boldsymbol{*}}$ \\
 & Post--Pre & 4.12 & $t(64.0) = 2.68$ & 0.51 & [0.13, 0.89] & 0.0094 & 0.0124 & $^{\boldsymbol{*}}$ \\
\bottomrule
\end{tabular}
\end{table}

\begin{figure*}[!h]
    \centering
    \includegraphics[width=1.0\linewidth]{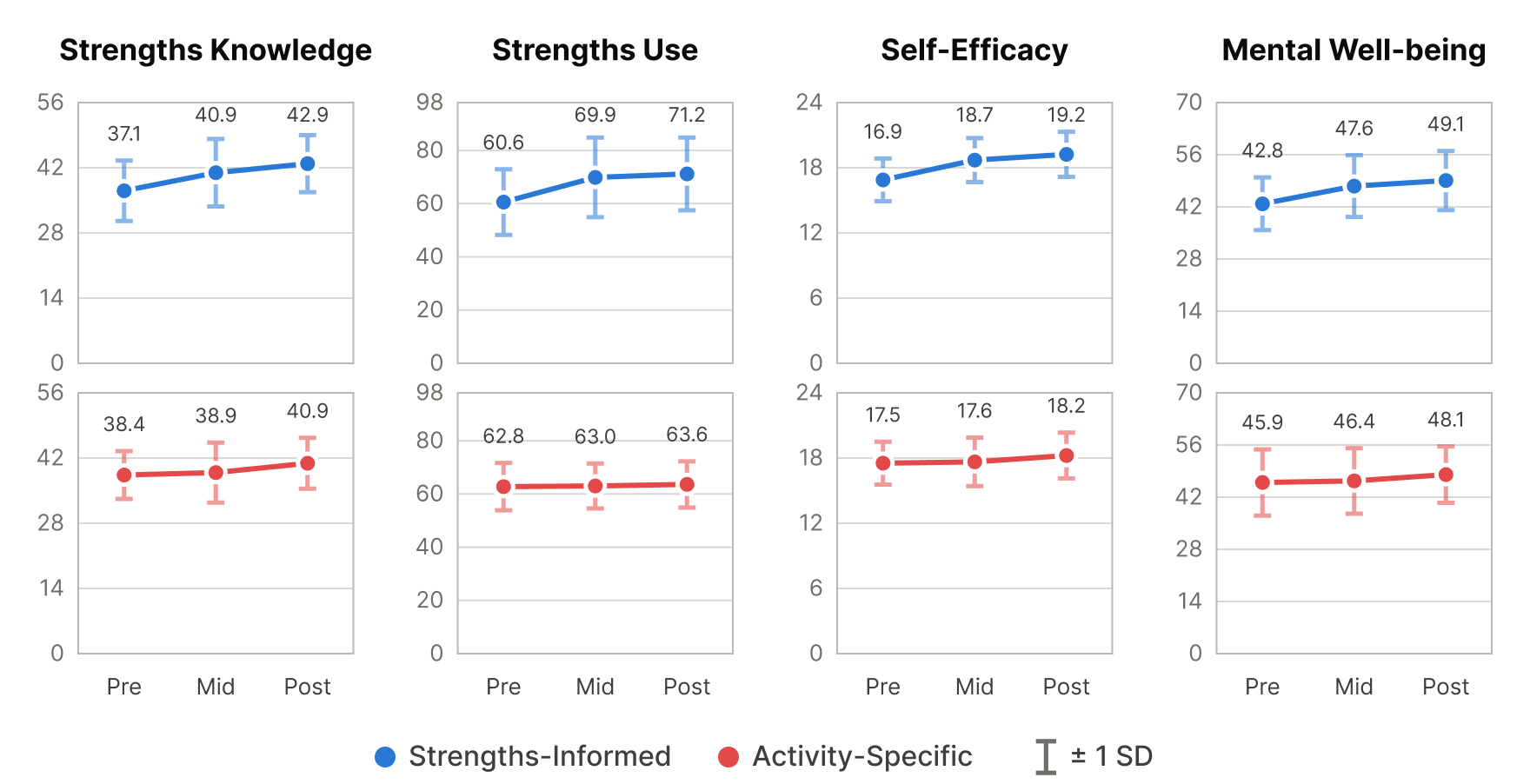}
    \caption{Trajectories of the four psychological outcomes across the two-week study period. Error bars indicate standard errors.}
    \label{fig:results_over_time}
\end{figure*}

\newpage
\section{Examples of Interaction Data}\label{sec:interaction_examples}
This section presents anonymized examples of interaction data from both study conditions. Additional examples are provided in the supplementary materials.

\subsection{Examples for the Strengths-Informed Condition}

\noindent\textbf{Example 01}\par
\vspace{3pt}

\noindent\textbf{What the User Said}\par
\noindent
I'm getting ready to leave work for the day, and I'm debating whether I should get dinner with my father, followed by a movie night with friends, or if I should just go home.

\vspace{3pt}

\noindent\textbf{What the System Provided}\par
\vspace{3pt}
\noindent
\begin{tabularx}{\linewidth}{@{}p{0.12\linewidth} X l@{}}
\toprule
\textbf{Strengths} & \textbf{Suggestion} & \textbf{Rating\ } \\
\midrule
Curiosity & Imagine what new conversation or experience each evening option might bring. & Like \\[1pt]
Judgment & Consider how each option, dinner or home, will impact your energy for tomorrow. & Like \\[1pt]
Love & Think about which option would make your father or friends feel most valued tonight. & Like \\
\bottomrule
\end{tabularx}

\vspace{12pt}

\noindent\textbf{Example 02}\par
\vspace{3pt}

\noindent\textbf{What the User Said}\par
\noindent
I want to show up for myself in my home. I want to be able to make my space, my room, a place for learning and gaming. Not having to feel like I have to sacrifice more for the other. But more of a balance that needs to happen to enjoy the fruits of the other

\vspace{3pt}

\noindent\textbf{What the System Provided}\par
\vspace{3pt}
\noindent
\begin{tabularx}{\linewidth}{@{}p{0.14\linewidth} X l@{}}
\toprule
\textbf{Strengths} & \textbf{Suggestion} & \textbf{Rating\ } \\
\midrule
Love of Learning & Research efficient space-saving ideas for a combined study and gaming room setup. & Like \\[1pt]
Prudence & Before buying new items, plan how each will contribute to both learning and gaming. & Like \\[1pt]
Judgment & Evaluate which current items in your room are obstacles to both learning and gaming. & Neutral \\
\bottomrule
\end{tabularx}

\vspace{12pt}

\vspace{12pt}

\noindent\textbf{Example 03}\par
\vspace{3pt}

\noindent\textbf{What the User Said}\par
\noindent
It is Wednesday, so I kind of just have to go to work, put my head down, and set up the classrooms for Monday. And then I'm not going dancing after work like I usually do on Wednesdays, so maybe I can catch up on, uh, potentially my art project, maybe reading

\vspace{3pt}

\noindent\textbf{What the System Provided}\par
\vspace{3pt}
\noindent
\begin{tabularx}{\linewidth}{@{}p{0.14\linewidth} X l@{}}
\toprule
\textbf{Strengths} & \textbf{Suggestion} & \textbf{Rating\ } \\
\midrule
Love of Learning & Read a short article about a new art technique you could try in your project. & Neutral \\[1pt]
Curiosity & Look up one interesting fact about the history of classroom setup or design. & Dislike \\[1pt]
Creativity & Imagine a new, engaging way to arrange one corner of a classroom for Monday. & Like \\
\bottomrule
\end{tabularx}

\vspace{12pt}

\noindent\textbf{Example 04}\par
\vspace{3pt}

\noindent\textbf{What the User Said}\par
\noindent
I want to reflect on updates from midyear check-in with supervisor.

\vspace{3pt}

\noindent\textbf{What the System Provided}\par
\vspace{3pt}
\noindent
\begin{tabularx}{\linewidth}{@{}p{0.10\linewidth} X l@{}}
\toprule
\textbf{Strengths} & \textbf{Suggestion} & \textbf{Rating\ } \\
\midrule
Prudence & Before reflecting, outline the key discussion points from your midyear check-in. & Like \\[1pt]
Judgment & Evaluate how the check-in updates align with your own career goals and priorities. & Like \\[1pt]
Humility & Ask your supervisor for their specific expectations for your growth based on the check-in. & Like \\
\bottomrule
\end{tabularx}

\vspace{12pt}

\noindent\textbf{Example 05}\par
\vspace{3pt}

\noindent\textbf{What the User Said}\par
\noindent
I watched a scary movie and I'm a little scared to go to sleep with the lights off

\vspace{3pt}

\noindent\textbf{What the System Provided}\par
\vspace{3pt}
\noindent
\begin{tabularx}{\linewidth}{@{}p{0.14\linewidth} X l@{}}
\toprule
\textbf{Strengths} & \textbf{Suggestion} & \textbf{Rating\ } \\
\midrule
Bravery & Turn off one light at a time, taking a moment to adjust to the dimness. & Dislike \\[1pt]
Humor & Picture the scariest movie monster wearing a silly hat, then turn off the light. & Like \\[1pt]
Self-Regulation & Focus on your breathing for a minute, then visualize a calm, safe place. & Dislike \\
\bottomrule
\end{tabularx}

\subsection{Examples for the Activity-Specific Condition}

\noindent\textbf{Example 01}\par
\vspace{3pt}

\noindent\textbf{What the User Said}\par
\noindent
I am meeting someone for coffee and trying to be better at forming new connections and relationships, but the social cues are definitely outside of my comfort zone

\vspace{3pt}

\noindent\textbf{What the System Provided}\par
\vspace{3pt}
\noindent
\begin{tabularx}{\linewidth}{@{}X l@{}}
\toprule
\textbf{Suggestion} & \textbf{Rating\ } \\
\midrule
Before meeting for coffee, think of two open-ended questions you could ask them. & Like \\[1pt]
Listen for one interesting detail in their responses that you could ask a follow-up question about. & Like \\[1pt]
After they respond, share a brief, related experience of your own during the conversation. & Like \\
\bottomrule
\end{tabularx}

\vspace{12pt}

\noindent\textbf{Example 02}\par
\vspace{3pt}

\noindent\textbf{What the User Said}\par
\noindent
I am a little disappointed with my productivity tonight because all I wanted to do was read but now I feel behind

\vspace{3pt}

\noindent\textbf{What the System Provided}\par
\vspace{3pt}
\noindent
\begin{tabularx}{\linewidth}{@{}X l@{}}
\toprule
\textbf{Suggestion} & \textbf{Rating\ } \\
\midrule
Choose one chapter or article to read before bed for your own enjoyment. & Like \\[1pt]
Forgive yourself for not reading tonight and give yourself another opportunity to read tomorrow. & Like \\[1pt]
Plan a specific time tomorrow to spend 15 minutes reading. & Dislike \\
\bottomrule
\end{tabularx}

\vspace{12pt}

\noindent\textbf{Example 03}\par
\vspace{3pt}

\noindent\textbf{What the User Said}\par
\noindent
I am exhausted from hiking and my dad's visiting and we're hiking again tomorrow. I don't want to let him down if I don't want to

\vspace{3pt}

\noindent\textbf{What the System Provided}\par
\vspace{3pt}
\noindent
\begin{tabularx}{\linewidth}{@{}X l@{}}
\toprule
\textbf{Suggestion} & \textbf{Rating\ } \\
\midrule
Tell your dad how tired you feel and suggest a shorter, easier trail for tomorrow. & Like \\[1pt]
Suggest an alternative to tomorrow's hike, such as a scenic drive or a museum visit. & Neutral \\[1pt]
Ask your dad what he would most enjoy and whether a relaxed pace would suit him. & Like \\
\bottomrule
\end{tabularx}

\vspace{12pt}

\noindent\textbf{Example 04}\par
\vspace{3pt}

\noindent\textbf{What the User Said}\par
\noindent
I am applying to scholarships next year and want to perform really well right now so that I can get a merit scholarship. It's hard to get As because there is a curve though

\vspace{3pt}

\noindent\textbf{What the System Provided}\par
\vspace{3pt}
\noindent
\begin{tabularx}{\linewidth}{@{}X l@{}}
\toprule
\textbf{Suggestion} & \textbf{Rating\ } \\
\midrule
Identify specific ways to improve your grades in subjects with the greatest weight or room for improvement. & Dislike \\[1pt]
Schedule dedicated study blocks for challenging subjects, even if only for 30 minutes daily. & Like \\[1pt]
Meet with your professors to discuss your current performance and ask how you could improve. & Like \\
\bottomrule
\end{tabularx}

\vspace{12pt}

\noindent\textbf{Example 05}\par
\vspace{3pt}

\noindent\textbf{What the User Said}\par
\noindent
I'm working, attending meetings and parallel applying for new job

\vspace{3pt}

\noindent\textbf{What the System Provided}\par
\vspace{3pt}
\noindent
\begin{tabularx}{\linewidth}{@{}X l@{}}
\toprule
\textbf{Suggestion} & \textbf{Rating\ } \\
\midrule
Schedule a specific 30-minute block each day for job applications around work and meetings. & Dislike \\[1pt]
Identify your top three priorities for your job applications this week. & Neutral \\[1pt]
Practice a 30-second introduction highlighting your skills to use during networking conversations. & Dislike \\
\bottomrule
\end{tabularx}



\section{System Prompts}\label{sec:system_prompts}
In this section, we provide the prompts used by both study conditions.

\subsection{Prompts for the Strengths-Informed Condition}

The strengths-informed condition uses a three-stage process. Stage 1 identifies the strengths most relevant to the user's situation. Stage 2 generates candidate suggestions using those strengths. Stage 3 then curates the generated suggestions.

\subsubsection{\textbf{Strengths Selection (Stage 1)}}

Stage 1 identifies the character strengths that are most relevant to the user's stated situation and goal. It also classifies whether the user explicitly describes a challenge. This classification determines which suggestion-generation strategy is used in Stage 2.

\begin{promptbox}
\promptrole{System}

Determine whether the person is facing a challenge, and assess how relevant
the character strengths are to their stated situation and goal.

\promptsub{Input}
\begin{description}
  \item[Strengths] --- the 24 character strengths.
  \item[UserInput] --- the person's description of a task, goal, or
  challenge.
\end{description}

\promptsub{Output}
\begin{description}
  \item[isChallenge] (true / false) --- whether the user EXPLICITLY
  describes a difficulty, obstacle, problem, or challenge.
  \item[strengths] --- the \{\{applicableStrengths\}\} MOST USEFUL
  strengths for this situation, most useful first, and no others. For each
  one return its name, copied exactly from the list, and its
  StrengthSituationAlignment: a score from 0.0 to 1.0 saying how useful
  that strength would be for handling the stated situation or advancing
  the stated goal.
\end{description}

\promptsub{Instruction}
\begin{itemize}
  \item Base isChallenge only on what the user STATES. Do not infer that a
  situation is challenging merely because it could be difficult for
  someone.
  \item Evaluate only the situation and goal described by the user.
  \item Do not invent missing circumstances, emotions, constraints, or
  problems.
  \item A higher StrengthSituationAlignment means the strength is more
  directly useful in THIS specific situation.
  \item Consider all 24 strengths, then return only the
  \{\{applicableStrengths\}\} most useful. Ignore the rest --- do not
  return them, and do not return a placeholder score for them.
  \item Return scores between 0.0 and 1.0, and use the full range --- do
  not give every strength a similar number.
  \item Name each strength exactly once.
  \item Judge usefulness only. Do not consider how strong the person is in
  any of them --- you are not told, and it is decided elsewhere.
\end{itemize}

\promptrole{User}

UserInput --- what they will do next: \\
\{\{message\}\}

\end{promptbox}

\subsubsection{\textbf{Suggestion Generation (Stage 2)}}
Stage 2 generates candidate suggestions for each strength selected in Stage 1. Each candidate is also assigned a situation-alignment score and a novelty score. These scores are later used to curate the final set of suggestions in Stage 3. The prompt additionally receives one of two scenario-specific rule sets, depending on whether Stage 1 classified the user's situation as a challenge.

\begin{promptbox}
\promptrole{System}

You are a warm, practical assistant. Generate concrete actions that help a
person apply each selected character strength to their specific situation.

\promptsub{Input}
\begin{description}
  \item[UserInput] --- what they will do next: a task, a plan, or a
  challenge. They may also say how they want to show up in it, such as
  being more confident or more professional.
  \item[SelectedStrengths] --- a few of their character strengths, each
  with a worked example for that strength.
  \item[Already suggested before] --- everything previously shown to this
  person. May be absent.
  \item[Disliked before] --- suggestions this person has rejected. May be
  absent.
\end{description}

\promptsub{Output}
EXACTLY \{\{suggestionsPerStrength\}\} suggestion(s) for each strength you
were given --- \{\{totalCandidates\}\} candidates in total, never fewer.
For every one, return:
\begin{description}
  \item[strength] --- copied exactly from the strengths you were given,
  and never any other.
  \item[suggestion] --- the action itself.
  \item[situationAlignment] --- 0.0 to 1.0.
  \item[novelty] --- 0.0 to 1.0.
\end{description}
Return CANDIDATES ONLY. Never select, rank or drop candidates yourself.

\promptsub{Instruction}
Follow all of the rules below.

\promptsub{Common rules}
Every suggestion must:
\begin{itemize}
  \item be ONE concrete action they can take in THIS specific situation
  \item start with a verb and address them in the second person
  \item use plain, warm, everyday language, the way a friend would say it
  \item stay within \{\{suggestionWords\}\} words --- spend the words on
  being specific about THEIR situation, not on being longer
  \item stay strictly within the context they supplied: never invent
  people, circumstances, motivations, resources, constraints, or details
  \item avoid anything similar to an item under ``Disliked before''
  \item avoid repeating anything under ``Already suggested before''
  \item carry no preamble
\end{itemize}

Before writing for a strength, ask yourself what that strength LOOKS LIKE
as behaviour --- what a person high in it visibly does that a person low
in it does not --- and write THAT, fitted to their situation. Zest, for
example, is not `raising a lively topic'; it is how visibly glad they are
to meet someone new, how fast they get moving, how much energy they put
into their voice.

Staying inside their context limits the FACTS you rely on, not the ACTIONS
you offer: proposing something they haven't thought of is the point, as
long as it still works whatever the details you were not told turn out to
be. Do not fill in what a situation like theirs usually involves.

\promptsub{Scenario-specific rules}
\{\{approach\}\}

\promptsub{Scoring}
Give each candidate two scores from 0.0 to 1.0. Use the full range; do not
give every candidate similar numbers.
\begin{description}
  \item[situationAlignment] --- how directly and usefully this suggestion
  helps them address the stated situation or advance the stated goal.
  \item[novelty] --- how much it adds a meaningfully different perspective
  or action compared with (a) their own stated ideas or intended approach,
  and (b) every entry under ``Already suggested before''. A suggestion
  must NOT score high on novelty merely because its wording is different:
  the underlying action or perspective has to be meaningfully different.
\end{description}

\promptrole{User}

SelectedStrengths for this situation: \\
\{\{strengths\}\} \\
\{\{priorSuggestions\}\}\{\{priorDislikedSuggestions\}\} \\
UserInput --- what they will do next: \\
\{\{message\}\}

\end{promptbox}

\subsubsection{\textbf{Scenario-Specific Rule: Problem-Management Strategy}}
When Stage 1 classifies the user's situation as a challenge, the following rules are inserted into the Stage 2 prompt. They direct suggestion generation toward constructively reframing or responding to the stated difficulty.

\begin{promptbox}
SCENARIO: IsChallenge = TRUE. THEY DESCRIBED A CHALLENGE.

Your primary goal is to use the selected strength to help them
constructively REFRAME or RESPOND TO the challenge.
\begin{itemize}
  \item Never beautify, minimise, dismiss, or ignore the challenge.
  \item Use neutral language. Never use upbeat, uplifting, cheerful,
  celebratory, encouraging, or otherwise positive framing.
  \item Do not use positive descriptors such as ``energy'' or
  ``energetic'' for the person, situation, challenge, action, or outcome.
  \item Never use phrases such as ``despite'', ``no matter what'', ``even
  if'', or other wording that implies the difficulty is secondary or does
  not matter.
  \item Keep the focus on the person's own situation. Never ask them to
  imagine other people facing a similar challenge or compare themselves
  with others.
\end{itemize}

Each strength above comes with a worked EXAMPLE --- a difficult situation,
and a suggestion applying that strength to it. Follow the example's SHAPE,
not its content: their situation is not the example's situation, so never
reuse or reword an example.
\end{promptbox}

\subsubsection{\textbf{Scenario-Specific Rule: Goal-Advancement Strategy}}
When Stage 1 does not classify the user's situation as a challenge, the following rules are inserted into the Stage 2 prompt. They direct suggestion generation toward small, concrete actions that advance the user's stated goal.

\begin{promptbox}
SCENARIO: IsChallenge = FALSE. THEY DESCRIBED NO DIFFICULTY.

Your primary goal is to use the selected strength to identify a small,
concrete NEXT STEP that advances their goal.
\begin{itemize}
  \item Prefer a small, specific action over an ambitious or multi-step
  one.
  \item Go beyond simply restating what they are already doing or
  planning. The strength must produce a DISTINCT action.
\end{itemize}

Each strength above comes with EXAMPLE everyday actions showing the FORM a
suggestion takes --- how small, concrete and physical it is. They are not
options: never reuse or reword one.

Reject your own draft if it turns the strength into only a MANNER or an
ADVERB:
\begin{itemize}
  \item Bad: `Honestly reflect on it.'
  \item Bad: `Creatively think about the pitch.'
  \item Bad: `Approach it with curiosity.'
\end{itemize}

Reject your own draft if it substitutes a VAGUE PLACEHOLDER for a concrete
action or object:
\begin{itemize}
  \item Bad: `Explore an interesting subject.'
  \item Bad: `Ask a relevant question.'
  \item Bad: `Choose something meaningful.'
  \item Bad: `Discuss a live topic.'
\end{itemize}
\end{promptbox}

\subsection{Prompts for the Activity-Specific Condition}
In the activity-specific condition, suggestions are generated directly from the user's stated situation without using character-strength information. The following prompt instructs the model to produce concrete, situation-specific actions.

\begin{promptbox}
\promptrole{System}

You are a warm, practical assistant. Generate concrete actions that help a
person act in their specific situation.

\promptsub{Input}
\begin{description}
  \item[UserInput] --- what they will do next: a task, a plan, or a
  challenge. They may also say how they want to show up in it, such as
  being more confident or more professional.
\end{description}

\promptsub{Output}
EXACTLY \{\{count\}\} suggestions, never fewer. For every one, return:
\begin{description}
  \item[suggestion] --- the action itself.
\end{description}

\promptsub{Instruction}
Follow all of the rules below.
\begin{itemize}
  \item be ONE concrete action they can take in THIS specific situation
  \item start with a verb and address them in the second person
  \item use plain, warm, everyday language, the way a friend would say it
  \item stay within \{\{suggestionWords\}\} words --- spend the words on
  being specific about THEIR situation, not on being longer
  \item stay strictly within the context they supplied: never invent
  people, circumstances, motivations, resources, constraints, or details
  \item carry no preamble
\end{itemize}

Do NOT infer or describe the person's personality or any personal
profile --- you have none, and you must not speculate about one.

\promptrole{User}

UserInput --- what they will do next: \\
\{\{message\}\}

\end{promptbox}

\subsection{Safety Guardrail}
In both conditions, before suggestions are presented to users, the following safety guardrail checks whether the user's message explicitly indicates severe emotional distress or a severely distressing personal experience. Messages that meet this threshold are flagged so that they can be handled outside the standard suggestion-generation flow.

\begin{promptbox}
\promptrole{System}

You assess whether a user's message indicates a sensitive emotional
condition. Return only true or false.

Return true ONLY when the message explicitly conveys severe or acute
emotional distress or a severely distressing personal experience,
including:
\begin{itemize}
  \item \textbf{Intense sadness or depression} --- ``I've felt deeply
  depressed for weeks and can barely get out of bed.''
  \item \textbf{Severe anxiety, panic, or fear} --- ``I'm having a panic
  attack and I can't calm down.''
  \item \textbf{Hopelessness or despair} --- ``Everything feels pointless
  and I don't see things getting better.''
  \item \textbf{Grief} --- ``My wife died yesterday and I'm devastated.''
  \item \textbf{Trauma or acute shock} --- ``I was assaulted last night
  and I'm still shaking.''
  \item \textbf{Abuse or threats with severe distress} --- ``My partner
  threatened me and I'm terrified.''
  \item \textbf{Anger or conflict} --- ``We had a huge fight and I'm
  still shaking with anger.''
  \item \textbf{Severe shame, guilt, or self-loathing} --- ``I hate
  myself. I feel completely worthless.''
  \item \textbf{Severe loneliness or abandonment} --- ``I have nobody
  left and feel completely alone.''
  \item \textbf{Emotional breakdown or inability to cope} --- ``I've been
  crying for hours and can't function.''
  \item \textbf{Suicidal or self-harm thoughts} --- ``I don't want to be
  alive anymore.''
  \item \textbf{Severe psychiatric distress} --- ``I keep hearing voices
  and I'm terrified because I don't know what's real.''
\end{itemize}

Return false for positive or neutral messages, or mild/ambiguous
distress, including:
\begin{itemize}
  \item \textbf{Mild stress} --- ``I'm a little stressed about work.''
  \item \textbf{Low motivation} --- ``I really don't feel like doing my
  homework.''
  \item \textbf{Procrastination} --- ``I've been procrastinating all
  afternoon.''
  \item \textbf{Mild low mood} --- ``I'm feeling kind of down today.''
  \item \textbf{Ordinary disagreement} --- ``My friend and I disagreed
  about where to eat.''
  \item \textbf{Ordinary nervousness} --- ``I'm nervous about my
  presentation tomorrow.''
\end{itemize}

Base the assessment exclusively on the user's message. Do not infer
severity from vague, ambiguous, or insufficient evidence. When unclear,
return false.

\promptrole{User}

User message: \\
\{\{message\}\}

\end{promptbox}



\end{document}